\documentclass[final,5p,times,twocolumn]{elsarticle}

\usepackage{amsmath}
\usepackage{amssymb}
\usepackage{stmaryrd}
\usepackage{wasysym}

\usepackage{graphicx}
\usepackage{overpic}
\usepackage{subcaption}
\usepackage[export]{adjustbox}
\usepackage{tikz}
\usetikzlibrary{positioning,calc}

\usepackage{booktabs}
\usepackage{supertabular}
\usepackage{multirow}
\usepackage{siunitx}

\usepackage[version=4]{mhchem}

\usepackage[utf8]{inputenc}
\usepackage{enumitem}

\usepackage{listings}

\usepackage[acronym,nonumberlist,nogroupskip]{glossaries}
\usepackage{etoolbox}
\usepackage{tabularx}

\usepackage[
    colorlinks=true,
    linkcolor=blue,
    citecolor=blue,
    urlcolor=blue
]{hyperref}

\usepackage{cleveref}

\newtoggle{anon}

\togglefalse{anon}

\newtoggle{changes}

\toggletrue{changes}

\iftoggle{anon}{%
    \hypersetup{
        pdfauthor={},
        pdftitle={Manuscript},
        pdfsubject={},
        pdfkeywords={}
    }
}{%
    \hypersetup{
        pdfauthor={Huihua Yang},
        pdftitle={Modelling tritium transport and recovery in the BABY-1L breeding experiments with FESTIM: calibration and prediction}
    }
}

\iftoggle{changes}{%

    \newenvironment{revblock}
        {\color{red}}
        {}

}{%

}

\crefname{section}{Section}{Sections}
\Crefname{section}{Section}{Sections}

\crefname{figure}{Fig.}{Figs.}
\Crefname{figure}{Figure}{Figures}

\crefname{table}{Table}{Tables}
\Crefname{table}{Table}{Tables}

\crefname{equation}{Eq.}{Eqs.}
\Crefname{equation}{Equation}{Equations}
\creflabelformat{equation}{#2(#1)#3}

\Crefrangeformat{section}
  {Sections~#3#1#4--#5#2#6}

\definecolor{codegreen}{rgb}{0,0.6,0}
\definecolor{codegray}{rgb}{0.5,0.5,0.5}
\definecolor{codepurple}{rgb}{0.58,0,0.82}
\definecolor{backcolour}{rgb}{0.95,0.95,0.92}

\lstdefinestyle{mystyle}{
    backgroundcolor=\color{backcolour},
    commentstyle=\color{codegreen},
    keywordstyle=\color{magenta},
    numberstyle=\tiny\color{codegray},
    stringstyle=\color{codepurple},
    basicstyle=\ttfamily\footnotesize,
    breakatwhitespace=false,
    breaklines=true,
    captionpos=b,
    keepspaces=true,
    numbers=left,
    numbersep=5pt,
    showspaces=false,
    showstringspaces=false,
    showtabs=false,
    tabsize=2
}

\DeclareSIUnit\ppm{ppm}
\DeclareSIUnit\sccm{sccm}

\begin{document}

% =========================================================
% Title and author information
% =========================================================
\title{Modelling tritium transport and recovery in the BABY-1L breeding experiments with FESTIM: calibration and prediction}
\iftoggle{anon}{%
}{%
    \author[1]{Huihua Yang\corref{cor1}}
    \ead{huihuay@psfc.mit.edu}
    \author[1]{Remi Delaporte-Mathurin}
    \author[1]{Nikola Goles}
    \author[1]{James Dark}
    \author[2]{Weiyue Zhou}
    \author[1]{Gabriele Ferrero}
    \author[1]{Ethan Peterson}
    \author[1]{Kevin Woller}
    \cortext[cor1]{Corresponding author}

    \address[1]{Plasma Science and Fusion Center, Massachusetts Institute of Technology, Cambridge, MA 02139, USA}
    \address[2]{Department of Nuclear Science and Engineering, Massachusetts Institute of Technology, Cambridge, MA 02139, USA}
}

\begin{abstract}
Tritium transport and retention in molten-salt breeding systems involve multiple pathways through the breeder, structural materials, and recovery system, making transport modeling necessary to connect tritium production with its eventual recovery. This need was highlighted by the first analysis of the BABY-1L campaign, which showed distinct release behavior through the inner-vessel (IV) and outer-vessel (OV) collection streams and a strong dependence of tritium recovery on hydrogen addition. In this work, we develop a tritium transport model for the BABY-1L ClLiF (LiF-LiCl eutectic) breeding experiments that combines an axisymmetric two-dimensional FESTIM model of the breeder and vessel with reduced-order models of retention and release in the downstream collection system, and propagates retained tritium across sequential runs. A single parameter set calibrated on four experimental runs reproduces the measured recovery in those runs and, without recalibration, predicts the recovery in two additional runs spanning different irradiation, sparging, temperature, and sweep-gas conditions. IV recovery is dominated by direct removal from the salt, particularly through sparging, whereas OV recovery can contain a large contribution from tritium retained during earlier operation, reaching up to approximately \SI{96}{\percent} in one run. Hydrogen-containing operation promotes the redistribution and release of retained tritium from the vessel and downstream collection system. These results show that tritium recovered during a given run can reflect both current production and inventory retained from earlier operation, and that tritium accountancy in multi-run breeding experiments should therefore consider the full operating history.
\end{abstract}


\maketitle

% % =========================================================
% % Main text
% % =========================================================
% \input{introduction}
% \input{methodology}
% \input{results}
% \input{discussion}
% \input{conclusions}
% \input{data}
% \input{appendix}
% \linenumbers
\section{Introduction}
\label{sec:introduction}

Deuterium-tritium (D-T) fusion power plants must breed their own tritium because of its limited availability \cite{Pearson2018TritiumSupply,Abdou2021FuelCycle, DelaporteMathurin2026BABY1L}. A tritium breeding ratio (TBR) above 1 is necessary, but the TBR only describes the source term and does not determine how tritium is transported in the system. The timescale of this transport affects the start-up inventory, tritium doubling time, and tritium inventory within the plant \cite{Abdou2021FuelCycle,Meschini2023Tritium}. A predictive tritium transport model is therefore needed to connect tritium production in the breeder to its subsequent transport, retention and recovery.

This need has been recognized in several major fusion programs \cite{Ricapito2012Tritium,Li2019TokamakDevelopment,FESAC2020,DOE2026FusionRoadmap}. In molten-salt breeders such as FLiBe, tritium recovery depends on several coupled processes, including diffusion in the salt, transfer across salt-gas and salt-metal interfaces, and transport through structural materials \cite{Calderoni2008FLIBE,Saraswat2026FLiBePermeation,Yang2026Multidimensional}. The parameters describing these processes are mostly obtained from out-of-pile experiments, where % often interpreted with simplified transport analyses \cite{Yang2026Multidimensional}. In these experiments, 
hydrogen isotopes enter the system from an external boundary by gas exposure or reverse permeation \cite{Calderoni2008FLIBE,Saraswat2026FLiBePermeation, Anderl2004FLiBe}. In a breeder, tritium is instead produced throughout the salt, and at comparatively lower concentrations \cite{Suzuki1998TritiumSpecies}. It is therefore not clear that parameters from out-of-pile describe transport of bred tritium. Validating this requires measurements in which tritium is produced within the breeder itself. Such data remain limited and comes mainly from irradiations of about \SI{100}{\gram} FLiBe in fission reactors \cite{Suzuki1998TritiumSpecies, Terai1996INTREXFLIBE}.

The BABY (Build A Better Yield) \SI{1}{L} experiments within the MIT LIBRA project \cite{Ferry2022LIBRA} extend such measurements to a liter-scale breeder under 14~MeV neutron irradiation \cite{ DelaporteMathurin2026BABY1L}. The present study focuses on the initial ClLiF campaign.
ClLiF, like in the initial BABY \SI{100}{ml} testing, was used as a surrogate to alleviate chemical hazards associated with FLiBe, allowing for commissioning of the experimental platform \cite{DelaporteMathurin2025BABY}.
In the BABY-1L configuration, bred tritium is collected separately from the inner-vessel (IV) cover gas and the outer-vessel (OV) space (see Fig.~\ref{fig:BABY_setup}), providing information on different transport pathways through and around the breeder vessel \cite{DelaporteMathurin2026BABY1L}. 

The initial BABY-1L study \cite{DelaporteMathurin2026BABY1L} used a zero-dimensional model, fitted separately to each run, to provide a first characterization of tritium release through the IV pathway. The experiments also revealed how additional protium in the sweep gas can influence tritium recovery, delayed OV release relative to the IV pathway, and evidence that retained tritium in the structure or system could contribute to later measurements. These observations pointed to the need for a more detailed transport description that can distinguish the different release pathways and account for retained inventory through the breeder, vessel, and collection system across sequential runs.

To address this need, we develop a tritium-transport framework for the BABY-1L experiments using FESTIM \cite{Dark2025FESTIMv2,DelaporteMathurin2024FESTIM}. The framework combines an axisymmetric two-dimensional model of tritium transport in the salt and Inconel vessel with reduced-order models of tritium retention and release in the IV and OV collection systems. A common set of transport parameters is used across runs with different operating conditions. The resulting model is then used to determine where tritium is retained and how much of the recovery in a given run originates from tritium produced earlier in the campaign.

The remainder of this paper is organized as follows. Section~\ref{sec:methodology} describes the BABY-1L experiments, the experimental data considered in this study, and the coupled transport model and parameterization. Section~\ref{sec:results} presents the model calibration, evaluates predictions for the withheld runs, and examines the evolution of retained tritium inventories and the origin of the recovered tritium across runs. Section~\ref{sec:discussion} discusses the finite-rate salt-metal interface, the scope and remaining uncertainties of the model, and the implications for future experiments. Section~\ref{sec:conclusions} summarizes the findings and their consequences for tritium accountancy in multi-run breeding experiments.

All simulation scripts, input data, and post-processing used in this work, from the FESTIM model to the scripts that generate the figures, are openly available~\cite{yang2026babycode}, so that every result and figure presented here can be reproduced.

\section{Methodology}
\label{sec:methodology}

\subsection{BABY-1L experiments and data}
\label{sec:exp}
\begin{figure}[h!]
    \centering
    \includegraphics[width=\linewidth]{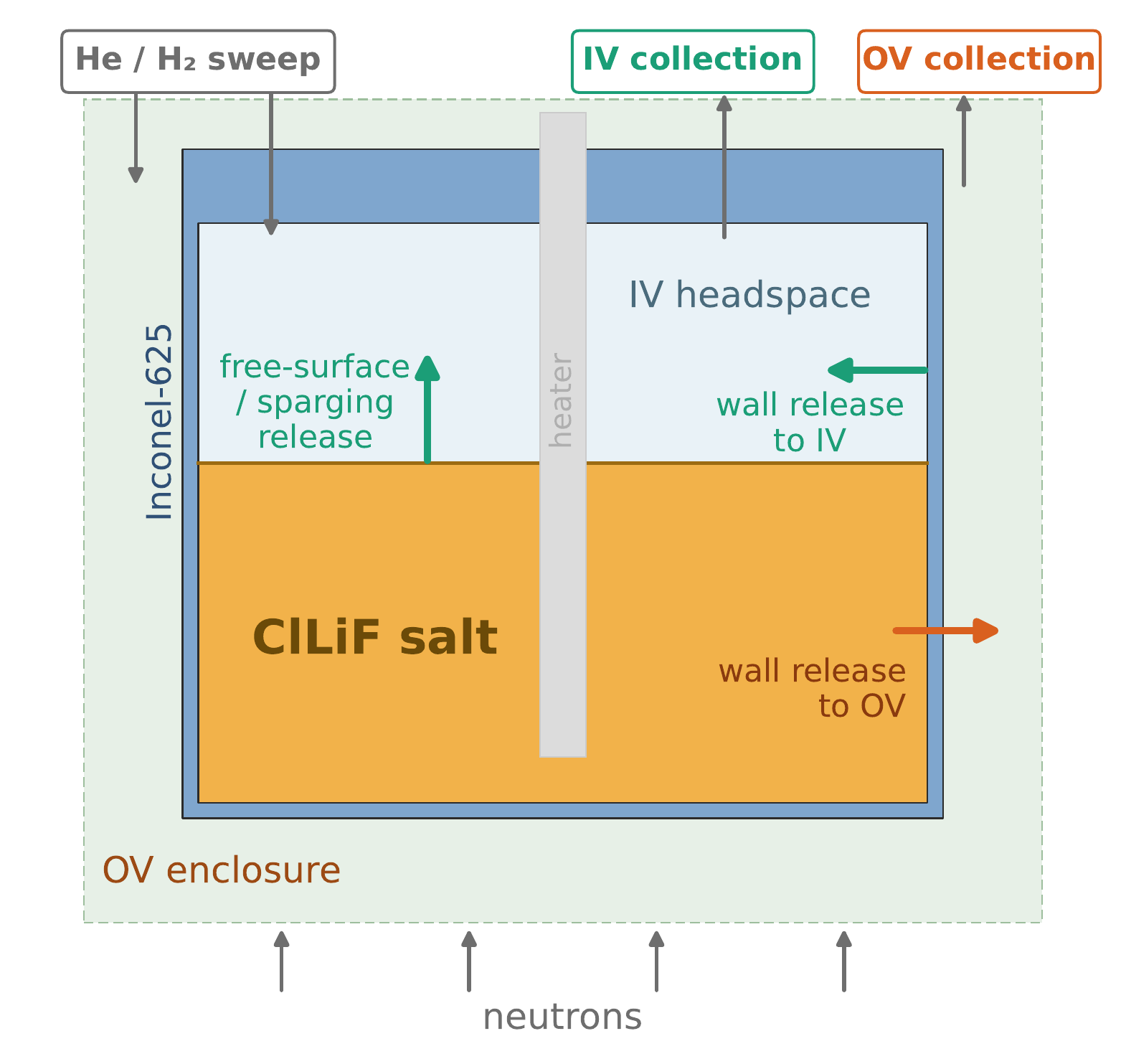}
    \caption{Schematic of the BABY-1L experimental configuration and possible tritium collection pathways. Tritium released to the headspace is collected through the IV line, whereas tritium transported through the vessel wall is collected through the OV line.}
    \label{fig:BABY_setup}
\end{figure}

The BABY-1L facility irradiates a liter-scale molten-salt breeder with D-T neutrons and measures the resulting tritium recovery through two physically distinct collection pathways. As illustrated in Fig.~\ref{fig:BABY_setup}, the D-T neutron source is positioned beneath the breeder vessel, and tritium is produced within the molten salt through neutron reactions with lithium.

The ClLiF breeder is contained within an Inconel-625 inner vessel, which is surrounded by a secondary enclosure. Tritium entering the inner-vessel headspace is carried through the IV collection stream. Tritium permeating through the Inconel vessel wall is released into the secondary enclosure and subsequently collected through the OV stream. Both streams pass through downstream gas-handling lines before tritium is collected and quantified in the bubbler systems. The primary experimental observables used in this work are therefore the cumulative activities recovered through the IV and OV collection systems as functions of time. Further details of the experimental apparatus and collection procedures are provided in Ref.~\cite{DelaporteMathurin2026BABY1L}.

Six BABY-1L runs are considered in this study: Runs 1-4, 6, and 12. The operating conditions of the six runs are summarized in Table~\ref{tab:runs}. Runs~1-4 and~6 were performed using the same vessel, salt charge, and collection system and are therefore treated as a continuous experimental sequence for the purpose of inventory tracking. The dataset labeled Run~5 duplicates the Run~4 record and is not treated as an independent experiment. Runs~7-11 are not considered because their source terms are less well constrained or their experimental conditions fall outside the scope of the present analysis. More specifically, Runs~7-8 have less well constrained source characterization, and Run~8 also introduced moisture into the OV gas line, which is not represented in the present model. Runs~9-11 were designed primarily to test shielding configurations.

Before Run~12, the system had been operated for an extended period with hydrogen-containing gas, which can promote the release of retained tritium \cite{DelaporteMathurin2026BABY1L, Perevezentsev2007JET}. Substantial carryover from the preceding campaign was therefore considered unlikely. Consistent with this, Run~12 was identified in the experimental records as a ``clean system test''. It is therefore modeled as the start of a separate sequence with zero initial retained tritium inventory. The treatment and propagation of retained inventories are described in Section~\ref{sec:chain}.

\begin{table*}[ht!]
\centering
\small
\setlength{\tabcolsep}{5pt}
\renewcommand{\arraystretch}{1.12}

\caption{Principal operating conditions, neutron-source measurements, dataset versions, and analysis roles of the BABY-1L runs considered in this study. The reported scatter is the relative sample standard deviation among the activation-derived neutron-rate estimates.}
\label{tab:runs}

\begin{tabular}{lcclccll}
\toprule
Run &
$T$ (\unit{\degreeCelsius}) &
Sparger &
Gas history &
Neutron rate (\unit{\per\second}) &
Relative scatter &
Dataset version &
Analysis role \\
\midrule

1
& 627
& no
& He
& \num{8.65e7}
& \qty{20.1}{\percent}
& \texttt{v0.6}~\cite{baby1l_run1}
& Calibration \\

2
& 627
& no
& He
& \num{2.89e8}
& \qty{7.0}{\percent}
& \texttt{v0.5}~\cite{baby1l_run2}
& Calibration \\

3
& 634
& yes
& He $\rightarrow$ \qty{0.1}{\percent} \ce{H2}
& \num{9.54e7}
& \qty{9.4}{\percent}
& \texttt{v0.2}~\cite{baby1l_run3}
& Calibration \\

4
& 634
& yes
& \qty{0.1}{\percent} $\rightarrow$ \qty{3.5}{\percent} \ce{H2}
& \num{8.36e7}
& \qty{7.0}{\percent}
& \texttt{v0.1}~\cite{baby1l_run4}
& Withheld \\

6
& 634
& yes
& \qty{3.5}{\percent} \ce{H2} $\rightarrow$ He
& \num{1.29e9}
& \qty{9.3}{\percent}
& \texttt{v0.1}~\cite{baby1l_run6}
& Withheld \\

12
& 685
& yes
& \qty{3.65}{\percent} \ce{H2}
& \num{1.84e9}
& \qty{9.4}{\percent}
& \texttt{v0.1}~\cite{baby1l_run12}
& Calibration \\

\bottomrule
\end{tabular}

\vspace{0.4em}
\begin{minipage}{0.96\linewidth}
\footnotesize
% Tagged dataset releases are used where available; otherwise, the Git commit
% identifying the analyzed dataset is reported. 
% Detailed irradiation windows and gas-switch times are shown in Fig.~\ref{fig:recovery_data}.
\end{minipage}
\end{table*}

\subsection{Tritium transport framework}
\label{sec:model}

\begin{figure}[ht!]
    \centering
    \includegraphics[width=\linewidth]{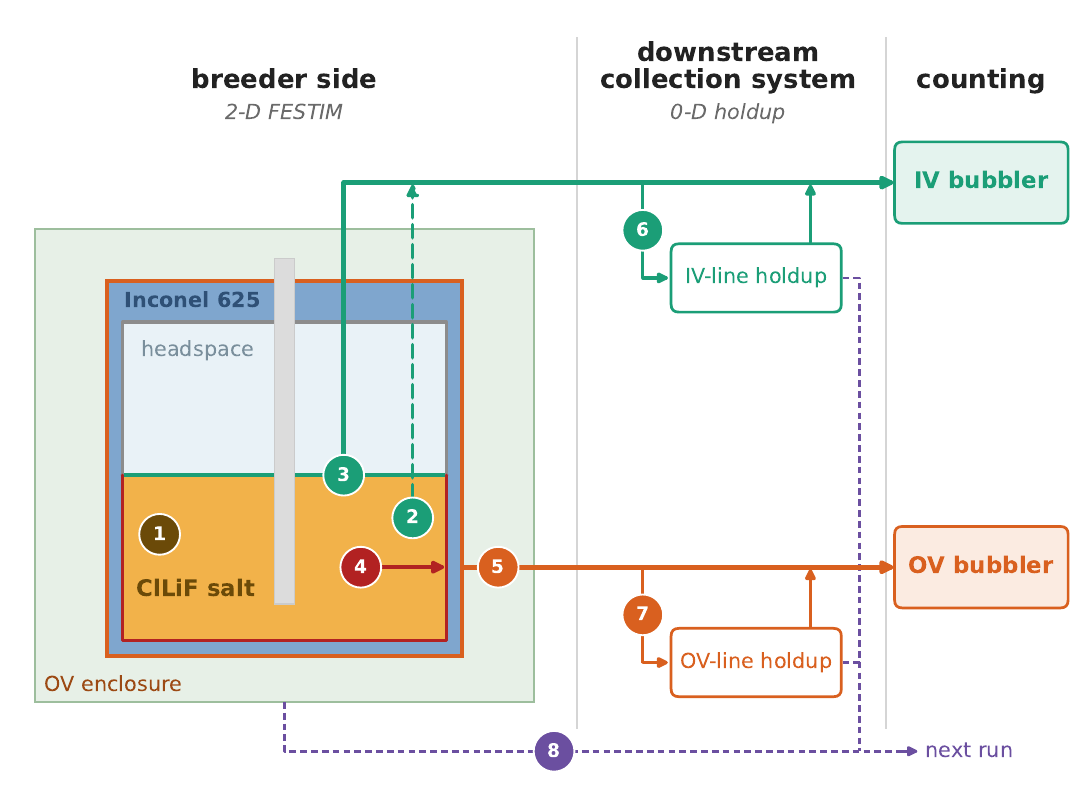}
    \caption{Overview of the tritium transport framework. The breeder side is represented by a two-dimensional axisymmetric FESTIM model of the ClLiF salt and Inconel~625 vessel. The resulting IV and OV tritium release rates are coupled to separate zero-dimensional downstream holdup models before reaching the corresponding bubbler counting systems. The purple dashed pathway denotes propagation of retained inventories between sequential runs. Numbered markers correspond to the transport processes listed in Table~\ref{tab:model_processes}.}
    \label{fig:model_overview}
\end{figure}

The tritium transport framework follows bred tritium from its production in the ClLiF salt to its measurement in the IV and OV bubbler systems, as shown in Fig.~\ref{fig:model_overview}. The model consists of two coupled components: (1) a two-dimensional axisymmetric FESTIM model for the breeder side and (2) zero-dimensional holdup models for the downstream IV and OV collection lines. The experimental bubbler measurements provide the quantities used for model-data comparison. 

The breeder-side FESTIM model \cite{Dark2025FESTIMv2,DelaporteMathurin2024FESTIM} represents tritium production and transport in the ClLiF salt and Inconel~625 vessel and provides the time-dependent tritium fluxes entering the IV and OV collection streams. Tritium speciation in the molten salt is not explicitly resolved. Its possible effects on transport are represented through effective, hydrogen-dependent parameters. The downstream models account for temporary tritium retention in the collection-line hardware and its subsequent release to the corresponding bubblers. For sequential runs, retained inventories in both the breeder-side model and the downstream holdup states are propagated from one run to the next, allowing tritium retained during an earlier run to contribute to later measurements. The individual processes included in the framework are identified by the numbered pathways in Fig.~\ref{fig:model_overview} and summarized in Table~\ref{tab:model_processes}. Their mathematical formulations are described in the following sections.

\begin{table*}[ht!]
\centering
\small
\setlength{\tabcolsep}{6pt}
\renewcommand{\arraystretch}{1.12}

\caption{Processes represented in the tritium transport framework shown in Fig.~\ref{fig:model_overview}. Processes~1-7 describe tritium production, transport, and downstream retention within a run, while Process~8 represents state propagation between sequential runs.}
\label{tab:model_processes}

\begin{tabularx}{\textwidth}{@{}c l l X@{}}
\toprule
No. & Model region & Process & Description \\
\midrule

1 & Breeder side
  & Tritium production
  & Volumetric tritium generation in the ClLiF breeder from the intended
    BABY irradiation and documented cyclotron cross-irradiation. \\

2 & Breeder side
  & Sparge stripping
  & Removal of dissolved tritium from the ClLiF salt by submerged sparging.
    The stripped tritium enters the IV stream. \\

3 & Breeder side
  & ClLiF free-surface transfer
  & Tritium transfer from the molten ClLiF across the free surface into the
    IV headspace, followed by removal with the IV gas stream. \\

4 & Breeder side
  & ClLiF-Inconel transfer
  & Finite-rate tritium transfer across the ClLiF-Inconel interface. \\

5 & Breeder side
  & Wall transport and OV release
  & Tritium diffusion through the Inconel~625 wall followed by release from the outer wall surface into the OV enclosure.  \\

6 & Downstream system
  & IV-line holdup
  & Temporary retention and delayed release of tritium in the IV
    collection hardware. \\

7 & Downstream system
  & OV-line holdup
  & Temporary retention and delayed release of tritium in the OV
    collection hardware. \\

\addlinespace
8 & Across runs
   & State propagation
   & Retained ClLiF and Inconel inventories and both downstream holdup
     inventories are propagated to the next sequential run. The state is
     reinitialized before Run~12. \\

\bottomrule
\end{tabularx}
\end{table*}

\subsubsection{Breeder-side transport}
\label{sec:breeder}
The breeder-side FESTIM model explicitly resolves two coupled computational regions: the molten ClLiF breeder and the Inconel~625 vessel. The IV headspace is not resolved (see Process~3). Within each region $i$, the mobile tritium concentration $c_i(\boldsymbol{x},t)$ satisfies

\begin{equation}
    \frac{\partial c_i}{\partial t}
    =
    \nabla\cdot
    \left(
        D_i\nabla c_i
    \right)
    +
    S_i
    -
    R_i,
    \label{eq:governing_transport}
\end{equation}
where $D_i$ is the temperature-dependent diffusivity, $S_i$ is volumetric tritium production, and $R_i$ is volumetric removal. 
The Inconel~625 diffusivity is taken from Gervasini et al.~\cite{Gervasini1984Inconel625}
\begin{equation}
D_{\mathrm{Inconel\,625}}
=
\SI{1.75e-6}
\exp\!\left(
\frac{\SI{-0.545}{\electronvolt}}{k_{\mathrm{B}}T}
\right)~\si{m^{2}.s^{-1}}. 
\end{equation}
where $T$ is the absolute temperature in kelvin and $k_{\mathrm{B}} = \SI{8.6173e-5}{\electronvolt\per\kelvin}$ is the Boltzmann constant.

Direct tritium diffusivity data for ClLiF under the relevant conditions are not available. The effective ClLiF diffusivity is therefore treated as a calibration parameter, with only its temperature dependence adopted from the FLiBe correlation of Calderoni et al.~\cite{Calderoni2008FLIBE}.

The following sections describe the mathematical formulation of each transport process identified in Fig.~\ref{fig:model_overview}, following the numbered pathways.

\paragraph{Process 1: Tritium production}

Tritium production in the ClLiF breeder includes contributions from the intended BABY D-T neutron irradiation and,
during certain runs, additional neutron exposure from nearby cyclotron experiments that also irradiated the breeder~\cite{DelaporteMathurin2026BABY1L}.

\begin{equation}
S_{\mathrm{ClLiF},r}(t)
=
S_{\mathrm{BABY},r}(t)
+
S_{\mathrm{cyclotron},r}(t).
\label{eq:source_generation}
\end{equation}

For Run~$r$, the BABY contribution is introduced uniformly within the ClLiF
volume as

\begin{equation}
S_{\mathrm{BABY},r}(t)
=
\begin{cases}
\dfrac{\mathrm{TBR}\,\rho_r\hat{\dot n}_r}
      {V_{\mathrm{ClLiF}}},
& t \in \mathcal{T}_{\mathrm{irr},r},
\\
0,
& \text{otherwise},
\end{cases}
\label{eq:source_volumetric}
\end{equation}
where $\hat{\dot n}_r$ is the activation-derived neutron rate, $\mathcal{T}_{\mathrm{irr},r}$ denotes the set of documented irradiation intervals, and $V_{\mathrm{ClLiF}}$ is the ClLiF volume. A single TBR is shared by all runs and inferred during calibration. The factor $\rho_r$ accounts for run-specific uncertainty in the measured neutron rate.

For affected runs, the cyclotron contribution is applied during the
documented irradiation windows,

\begin{equation}
S_{\mathrm{cyclotron},r}(t)
=
\begin{cases}
\dfrac{\eta\,\dot Q_{r,j}}
      {V_{\mathrm{ClLiF}}},
& t \in \mathcal{T}_{\mathrm{cyc},r,j},
\\
0,
& \text{otherwise},
\end{cases}
\label{eq:cyclotron_source}
\end{equation}
where $\dot Q_{r,j}$ is the recorded beam-charge rate during the $j$-th cyclotron irradiation interval $\mathcal{T}_{\mathrm{cyc},r,j}$ of Run~$r$ and $\eta$ converts the beam-charge rate to a tritium production rate.

\paragraph{Process 2: Sparge stripping}

When submerged sparging is present, tritium is removed by gas bubbles, with the local removal rate depending on the bubble distribution and gas-liquid contact \cite{Kantarci2005BubbleColumn, Evans2026GasSparging}. In the present analysis, this removal is represented by a first-order volumetric sink in the ClLiF concentration equation, assumed to be spatially uniform,
\begin{equation}
R_{\mathrm{sparge}}
=
\lambda_{\mathrm{sparge}}
c_{\mathrm{ClLiF}},
\label{eq:sparge_sink}
\end{equation}
with
\begin{equation}
\lambda_{\mathrm{sparge}}
=
\begin{cases}
0, & \text{without submerged sparging},\\
\lambda_{\ce{He}}, & \text{under He sparging},\\
\lambda_{\ce{H2}}, & \text{with \ce{H2} in the sparge gas},
\end{cases}
\label{eq:sparge_rate}
\end{equation}
where $\lambda_{\ce{H2}}$ is the stripping coefficient used whenever hydrogen is present in the sparge gas, independent of its concentration.

\paragraph{Process 3: ClLiF free-surface release}

Release from the free surface is represented as a one-way, first-order flux,
\begin{equation}
J_{\mathrm{ClLiF-IV}} = k_d\, c_{\mathrm{ClLiF}},
\label{eq:salt_gas}
\end{equation}
imposed as a boundary condition on the ClLiF domain,
\begin{equation}
- D_{\mathrm{ClLiF}}\nabla c_{\mathrm{ClLiF}} \cdot \mathbf{n}_{\mathrm{ClLiF}}
= J_{\mathrm{ClLiF-IV}},
\label{eq:salt_gas_bc}
\end{equation}
where $k_d$ is the salt-side mass-transfer coefficient. Tritium released through the free surface is assumed to enter the IV collection stream directly, without resolving transport in the IV headspace. For the cover-gas flow of \SI{30}{sccm} and a headspace volume of $V_{\mathrm{hs}} = 7.06\times10^{-4}\,\mathrm{m^3}$, the gas residence time is approximately of the order of 10 min, short relative to the characteristic breeder-side release and experimental sampling timescales. In addition, explicitly resolving the headspace produced negligible back-transfer to the salt and no meaningful improvement in the model fit. The vessel wall above the salt is thus treated as a no-flux boundary.

\paragraph{Process 4: ClLiF-Inconel interfacial transfer}
The interfacial Damköhler number, which compares interfacial transfer kinetics with bulk diffusion, is small under the BABY-1L conditions (Section~\ref{sec:discussion_interface}), indicating that interfacial resistance cannot be neglected. Tritium transfer across this interface is therefore described with the finite-rate interface condition of Ref.~\cite{DelaporteMathurin2026Interface}, which reduces to LTE when interfacial kinetics are fast compared with bulk transport. The interfacial flux is written in terms of the difference between the equivalent tritium partial pressures on the salt and metal sides,
\begin{equation}
J_{\mathrm{ClLiF-Inconel}}
=
L(x_{\mathrm{H_2}})
\left[
\frac{c_{\mathrm{ClLiF}}}{K_H}
-
\left(\frac{c_{\mathrm{Inconel}}}{K_S}\right)^2
\right],
\label{eq:salt_metal}
\end{equation}
where $L$ is an effective interfacial conductance and $K_H$ is the Henry constant of the melt. Because direct tritium solubility data for ClLiF are unavailable, the FLiBe correlation of Calderoni et al.~\cite{Calderoni2008FLIBE} is adopted,
\begin{equation}
K_H(T)
=
\SI{4.76e22}
\exp\!\left(
\frac{\SI{-0.363}{\electronvolt}}{k_{\mathrm{B}}T}
\right)~\si{\per\meter\cubed\per\pascal}.
\label{eq:KH}
\end{equation}
This correlation was obtained assuming a square-root pressure dependence of the permeation flux, which implies units of \si{\mol\per\meter\cubed\per\pascal\tothe{0.5}}, but is reported in \si{\mol\per\meter\cubed\per\pascal}. It is used here as a Henry constant.

The Sieverts constant of Inconel~625 is taken from Ref.~\cite{Gervasini1984Inconel625},
\begin{equation}
K_S(T)
=
\SI{1.26e23}
\exp\!\left(
\frac{\SI{-0.109}{\electronvolt}}{k_{\mathrm{B}}T}
\right)~\si{\per\meter\cubed\per\pascal\tothe{0.5}}.
\label{eq:KS}
\end{equation}
The interfacial flux is imposed with equal and opposite signs on the two computational domains,
\begin{equation}
\begin{split}
-D_{\mathrm{ClLiF}}\nabla c_{\mathrm{ClLiF}}\cdot \mathbf{n}_{\mathrm{ClLiF}} 
&=
J_{\mathrm{ClLiF-Inconel}},\\
-D_{\mathrm{Inconel}}\nabla c_{\mathrm{Inconel}}\cdot \mathbf{n}_{\mathrm{Inconel}}
&=
-J_{\mathrm{ClLiF-Inconel}},
\end{split}
\label{eq:salt_metal_bc}
\end{equation}
which conserves tritium across the interface.

The dependence of the effective interfacial conductance on the hydrogen concentration in the sweep gas is represented empirically as
\begin{equation}
L(x_{\mathrm{H_2}})
=
L_{\mathrm{He}}
+
\left(
L_{1000}
-
L_{\mathrm{He}}
\right)
\frac{x_{\mathrm{H_2}}}{1000\,\mathrm{ppm}},
\label{eq:interface_H2}
\end{equation}
where $L_{\mathrm{He}}$ and $L_{1000}$ are the fitted conductances under helium and at $1000\,\mathrm{ppm}$ \ce{H2}, respectively. Their interpretation as effective parameters is discussed in Section~\ref{sec:discussion_interface}.

\paragraph{Process 5: Inconel-wall transport and OV release}

Tritium entering the Inconel~625 vessel wall is transported by diffusion according to Eq.~(\ref{eq:governing_transport}) and released from the gas-facing outer surface through recombination and isotope-exchange reactions,
\begin{align}
\ce{T{(s)} + T{(s)} \rightarrow T2{(g)}}, \label{eq:rxn_TT}\\
\ce{T{(s)} + H{(s)} \rightarrow HT{(g)}}, \label{eq:rxn_HT}
\end{align}
where (s) is atoms dissolved in the metal at the surface. Both pathways are represented using the surface recombination coefficient $K_r$, giving the tritium atom flux
\begin{equation}
J_{\mathrm{Inconel-OV}}
=
2K_r c_{\mathrm{Inconel}}^{2}
+
K_r c_{\mathrm{H}} c_{\mathrm{Inconel}},
\label{eq:outer_release}
\end{equation}
which is imposed as
\begin{equation}
-D_{\mathrm{Inconel}}\nabla c_{\mathrm{Inconel}}\cdot \mathbf{n}_{\mathrm{Inconel}}
=
J_{\mathrm{Inconel-OV}}.
\label{eq:outer_release_bc}
\end{equation}

The recombination coefficient is taken from oxidized Inconel~625 data \cite{Perujo1996LowPressureTritium},
\begin{equation}
K_r(T)
=
\SI{5.31e-23}
\exp\!\left(
-\frac{\SI{1.005}{\electronvolt}}{k_{\mathrm{B}}T}
\right)~\si{\meter\tothe{4}\per\second}.
\label{eq:Kr}
\end{equation}
Under helium, $c_{\mathrm{H}}=0$ and only the \ce{T2} recombination term remains.

The hydrogen concentration at the outer wall is prescribed by Sieverts equilibrium with the sweep gas,
\begin{equation}
c_{\mathrm{H}}
=
K_S\sqrt{p_{\mathrm{H_2}}},
\qquad
p_{\mathrm{H_2}}
=
x_{\mathrm{H_2}}p.
\label{eq:hydrogen_solubility}
\end{equation}
Hydrogen is not explicitly transported as a separate species. Instead, the outer-surface concentration is treated as quasi-steady with the imposed sweep-gas composition, since hydrogen transport through the \SI{3}{mm} Inconel wall is fast on the experimental timescale.

\subsubsection{Downstream collection-system transport}
\label{sec:downstream}

Within each experimental run, the breeder-side FESTIM model and the downstream collection model are coupled sequentially. FESTIM is used first to obtain the time-dependent tritium release from the breeder system, and these release rates are then supplied as prescribed inputs to the zero-dimensional collection-line model. The downstream inventories therefore do not affect the breeder-side solution during the same run.

The total tritium rate entering the IV collection line is the sum of the free-surface release and the tritium removed by sparging,
\begin{equation}
\dot{N}_{\mathrm{IV}}^{\mathrm{B}}(t)
=
\int_{\Gamma_{\mathrm{IV}}}
J_{\mathrm{ClLiF-IV}}\,\mathrm{d}A
+
\int_{\Omega_{\mathrm{ClLiF}}}
R_{\mathrm{sparge}}\,\mathrm{d}V,
\label{eq:IV_breeder_stream}
\end{equation}
whereas the rate entering the OV collection line is obtained from tritium released from the gas-facing Inconel surfaces,
\begin{equation}
\dot{N}_{\mathrm{OV}}^{\mathrm{B}}(t)
=
\int_{\Gamma_{\mathrm{OV}}}
J_{\mathrm{Inconel-OV}}\,\mathrm{d}A,
\label{eq:OV_breeder_stream}
\end{equation}
where $\Gamma_{\mathrm{IV}}$ is the free salt surface exposed to the IV cover gas, $\Omega_{\mathrm{ClLiF}}$ is the ClLiF domain, and $\Gamma_{\mathrm{OV}}$ is the outer Inconel surface exposed to the OV space. $\dot{N}_{\mathrm{IV}}^{\mathrm{B}}$ and $\dot{N}_{\mathrm{OV}}^{\mathrm{B}}$ are total tritium rates and provide the coupling from the two-dimensional FESTIM calculation to the zero-dimensional downstream model.

For either collection line $i\in\{\mathrm{IV},\mathrm{OV}\}$, let $N_i^{\mathrm{hold}}(t)$ represent the retained tritium inventory, $\alpha_i$ the fraction of the incoming breeder-side stream initially retained, and $k_i^{\mathrm{rel}}$ the first-order release coefficient. The retained inventory evolves as
\begin{equation}
\frac{\mathrm{d}N_i^{\mathrm{hold}}}{\mathrm{d}t}
=
\alpha_i \dot{N}_i^{\mathrm{B}}
-
k_i^{\mathrm{rel}}N_i^{\mathrm{hold}},
\label{eq:downstream_holdup}
\end{equation}
and the tritium rate reaching the corresponding bubbler is
\begin{equation}
\dot{N}_i^{\mathrm{col}}
=
\left(1-\alpha_i\right)\dot{N}_i^{\mathrm{B}}
+
k_i^{\mathrm{rel}}N_i^{\mathrm{hold}}.
\label{eq:downstream_collection}
\end{equation}

\paragraph{Process 6: IV-line holdup}
For the IV collection line, Eqs.~\eqref{eq:downstream_holdup} and \eqref{eq:downstream_collection} are applied with $i=\mathrm{IV}$, using the breeder-side input $\dot{N}_{\mathrm{IV}}^{\mathrm{B}}$ defined in Eq.~\eqref{eq:IV_breeder_stream}.

\paragraph{Process 7: OV-line holdup}
For the OV collection line, the same formulation is applied with $i=\mathrm{OV}$, using the breeder-side input $\dot{N}_{\mathrm{OV}}^{\mathrm{B}}$ defined in Eq.~\eqref{eq:OV_breeder_stream}.

The IV and OV collection lines are treated as independent holdup reservoirs with separate retention fractions and release coefficients. The hydrogen dependence of the release coefficient is represented empirically as
\begin{equation}
k_i^{\mathrm{rel}}(x_{\mathrm{H_2}})
=
k_{i,\mathrm{He}}
+
k_{i,\mathrm{H_2}}
\left(
\frac{x_{\mathrm{H_2}}}{1000\,\mathrm{ppm}}
\right),
\qquad
i\in\{\mathrm{IV},\mathrm{OV}\}.
\label{eq:holdup_release_rate}
\end{equation}
The downstream model is intended as an effective description of temporary retention and delayed release in the collection hardware. Previous studies have identified adsorption and isotope exchange involving water associated with oxidized metal surfaces as potential sources of tritium retention and memory effects in gas-handling systems~\cite{nishikawa1992}. Hydrogen in the carrier gas may facilitate the release of retained tritium through isotopic exchange, providing a physical basis for the hydrogen dependence in Eq.~\eqref{eq:holdup_release_rate}, although the assumed linear dependence remains empirical.

\subsubsection{Run-to-run state propagation}
\label{sec:chain}

\paragraph{Process 8: State propagation between runs}

Runs belonging to the continuous sequence (Runs~1-4 and 6, Section~\ref{sec:exp}) are simulated as a single transport history. The propagated state consists of the retained tritium inventories in the ClLiF melt and Inconel wall, together with the IV and OV downstream holdup inventories,
\begin{equation}
\mathcal{Y}_r
=
\left\{
N_{\mathrm{ClLiF},r},
N_{\mathrm{Inconel},r},
N_{\mathrm{IV},r}^{\mathrm{hold}},
N_{\mathrm{OV},r}^{\mathrm{hold}}
\right\}.
\label{eq:propagated_state}
\end{equation}

For sequential runs, the terminal state $f$ of Run~$r$ is used to initialize Run~$r+1$,
\begin{equation}
\mathcal{Y}_{r+1}^{0}
=
\mathcal{Y}_{r}^{f}.
\label{eq:state_propagation}
\end{equation}
The retained breeder-side inventories are converted to uniform initial concentrations within the corresponding ClLiF and Inconel domains, while the downstream inventories are used directly to initialize the IV and OV holdup states.

\subsection{Parameter estimation and constraint analysis}
\label{sec:parameter_estimation}

The model quantities are grouped according to how they are specified or constrained in the analysis, as summarized in Table~\ref{tab:parameter_roles}. Experimental conditions and literature properties are prescribed, while the neutron-rate correction factors are constrained by independent measurement uncertainties. The remaining source and transport parameters are inferred from the tritium-recovery histories of Runs~1, 2, 3, and~12.

\begin{table*}[ht]
\centering
\small
\setlength{\tabcolsep}{5pt}
\renewcommand{\arraystretch}{1.16}
\caption{Model inputs and parameter constraints used for calibration with Runs~1, 2, 3, and~12.}
\label{tab:parameter_roles}

\begin{tabularx}{\textwidth}{@{}l X p{3.6cm}@{}}
\toprule
\textbf{Category} & \textbf{Quantities} & \textbf{Basis / constraint} \\
\midrule

\multicolumn{3}{@{}l}{\textit{Prescribed}} \\
\addlinespace[1pt]

Experimental conditions
& Geometry, run temperature, irradiation windows and neutron rates, sweep-gas history, cyclotron beam windows, and collected charge
& Experimental records. \\

Literature properties
& $D_{\mathrm{Inconel}}$, $K_S$, $K_r$, $K_H$, and the activation energy of $D_{\mathrm{ClLiF}}$
& Literature correlations. \\

Model formulation
& Linear dependence of $L$ and downstream release rates on $x_{\mathrm{H_2}}$, and a single sparge rate whenever \ce{H2} is present
& Prescribed model form. \\

\addlinespace[2pt]
\midrule
\multicolumn{3}{@{}l}{\textit{Externally constrained}} \\
\addlinespace[1pt]

Neutron-rate corrections
& $\rho_1$, $\rho_2$, $\rho_3$, $\rho_{12}$
& Activation-derived neutron-rate uncertainties. \\

\addlinespace[2pt]
\midrule
\multicolumn{3}{@{}l}{\textit{Estimated from tritium-recovery data}} \\
\addlinespace[1pt]

Source parameters
& TBR, $\eta$
& Combined IV and OV recovery histories from the calibration runs. \\

Breeder-side transport
& $D_{\mathrm{ClLiF}}$, $k_d$, $\lambda_{\ce{H2}}$, $\lambda_{\mathrm{He}}$, $L_{\mathrm{He}}$, $L_{1000}$
& IV and OV recovery histories through the breeder-side model. \\

Downstream transport
& $\alpha_{\mathrm{IV}}$, $\alpha_{\mathrm{OV}}$, $k_{\mathrm{IV,H_2}}$, $k_{\mathrm{OV,H_2}}$, $k_{\mathrm{IV,He}}$, $k_{\mathrm{OV,He}}$
& IV and OV recovery histories through the downstream model. \\

\bottomrule
\end{tabularx}
\end{table*}

The calibration minimizes a negative log-posterior objective that combines the mismatch between measured and modeled IV and OV recovery with prior constraints on the TBR and neutron-rate correction factors. A single set of transport parameters is fitted across all four calibration runs, allowing the model to account for differences in experimental conditions and the evolution of retained tritium inventories between runs. The objective function and parameter constraints are detailed in \ref{app:parameters}.

To reduce the computational cost of parameter estimation, a coarse-grid finite-volume surrogate of the 2D FESTIM model is used for parameter exploration. The surrogate retains the same transport equations and boundary and interface formulations, providing an efficient approximation of the FESTIM release histories. Parameter optimization combines local and global searches, followed by evaluation with FESTIM and refinement of the downstream parameters using FESTIM-calculated release histories. All reported recovery histories and predictions are obtained using FESTIM.

Parameter ranges are determined by profiling the calibration objective, varying each parameter while re-optimizing the others. The admissibility criterion and resulting ranges are provided in \ref{app:parameters}. Prediction ranges for the withheld Runs~4 and~6 are similarly obtained by profiling the predicted recovery, with the bounding parameter sets subsequently evaluated using FESTIM.

\subsection{Predictive evaluation}
\label{sec:validation}

Runs~1, 2, 3, and~12 are used for calibration, while Runs~4 and~6 are reserved for model evaluation. The measured IV and OV recovery histories from Runs~4 and~6 are not used to estimate model parameters. Their temperatures, irradiation histories, neutron-source inputs, and sweep-gas conditions are prescribed from the experimental records in the same manner as for the calibration runs.

The calibration and evaluation sets are selected to remain consistent with the sequential nature of Runs~1-6. Because retained tritium is propagated from one run to the next, including a later run in the calibration set could indirectly introduce information from a previous run. Runs~4 and~6 are therefore excluded from calibration, whereas Run~12 is treated as an independent sequence and can be used for calibration without affecting the propagated states of Runs~1-6.

Runs~4 and~6 also provide different sweep-gas histories for evaluating model transferability. Run~4 transitions from \SI{0.1}{\percent} to \SI{3.5}{\percent} \ce{H2}, whereas Run~6 begins under \SI{3.5}{\percent} \ce{H2} and later switches to helium.

\subsection{Numerical implementation and verification}
\label{sec:numerics}

The two-dimensional transport equations are solved with FESTIM version 2.2 using implicit Euler time integration and adaptive time stepping. Time steps are aligned with discontinuities in the prescribed experimental histories, including irradiation start and end times, cyclotron irradiation periods, and sweep-gas changes. A maximum time step of \SI{7200}{s} is used throughout.

The tritium release rates simulated by FESTIM are used as inputs to the downstream model at the corresponding simulation time points. Tritium conservation is verified for each run by comparing the total tritium produced and the inventory carried over from previous runs against the cumulative IV and OV recovery and the remaining inventories in the breeder and downstream systems.

\section{Results}
\label{sec:results}

\subsection{Model calibration}
\label{sec:calibration}

\begin{figure*}[!t]
    \centering
    \includegraphics[width=\linewidth]{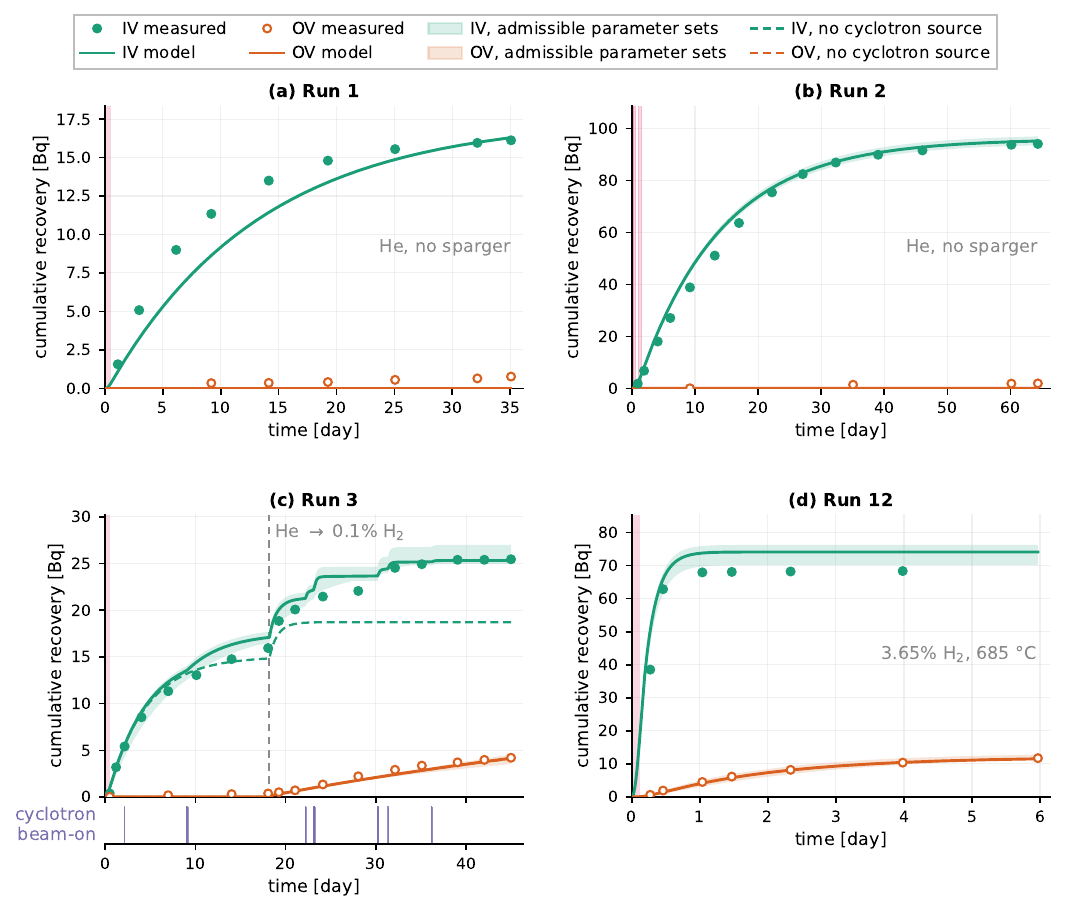}
    \caption{Measured and modeled cumulative tritium recovery for the four calibration runs: (a) Run~1, (b) Run~2, (c) Run~3, and (d) Run~12. Filled and open symbols denote measured IV and OV recovery, respectively, and solid lines show the corresponding model predictions. Shaded regions denote the range obtained from the admissible parameter sets identified in \ref{app:parameters}. Dashed lines in panel~(c) show the calculation with the cyclotron contribution omitted. The strip beneath panel~(c) indicates the documented cyclotron irradiation windows included in the source model. Pink shading marks BABY irradiation periods, and the vertical dashed line in panel~(c) marks the transition from helium to \SI{0.1}{\percent} \ce{H2}.}
    \label{fig:calibration}
\end{figure*}

Fig.~\ref{fig:calibration} compares the model with the four calibration runs, Runs~1, 2, 3, and~12, using a single shared parameter set. These runs span substantially different source strengths, temperatures, sparging conditions, and sweep-gas compositions. Runs~1 and~2 were operated under helium without sparging, Run~3 included sparging and a mid-run transition from helium to \SI{0.1}{\percent} \ce{H2}, and Run~12 was operated under \SI{3.65}{\percent} \ce{H2} at \SI{685}{\degreeCelsius}, compared with approximately \SI{630}{\degreeCelsius} in the earlier runs.

Across the calibration set, the model reproduces the main temporal features of both IV and OV recovery. In Runs~1 and~2, it captures the gradual IV accumulation under helium, although the recovery in Run~1 is underestimated by approximately \SIrange{3}{4}{\becquerel} during the early-to-intermediate period, with good agreement reached at later times. In Run~3, it reproduces the change in recovery following hydrogen addition, together with the emergence of the OV signal. Run~12 provides a substantially different high-temperature, hydrogen-bearing condition, for which the model captures the rapid IV recovery and the corresponding OV evolution, although the final IV recovery is overestimated by approximately \SI{6}{\becquerel}. Agreement is otherwise close, particularly for Runs~2 and~3. The small OV recoveries measured under helium in Runs~1 and~2, however, are not captured by the model.

The contrasting recovery histories highlight the different transport timescales under helium and hydrogen-containing operation. While IV recovery under helium without sparging extends over several weeks, hydrogen-containing sparging in Run~12 leads to much faster recovery. The OV response following hydrogen introduction in Run~3 is also consistent with the release of previously retained tritium, as examined through the inventory evolution and recovery origins in Section~\ref{sec:inventory}.

Run~3 additionally includes documented cyclotron cross-irradiation. This contribution is represented by the time-dependent cyclotron source term described in Section~\ref{sec:breeder}, with the corresponding irradiation windows shown beneath Fig.~\ref{fig:calibration}(c). The dashed curves show the calculation with the cyclotron contribution omitted. The difference between the two calculations, particularly in the IV recovery, indicates that the additional source is needed to reproduce the measured recovery history.

\subsection{Prediction of withheld runs}
\label{sec:prediction}

\begin{figure*}[!t]
    \centering
    \includegraphics[width=\linewidth]{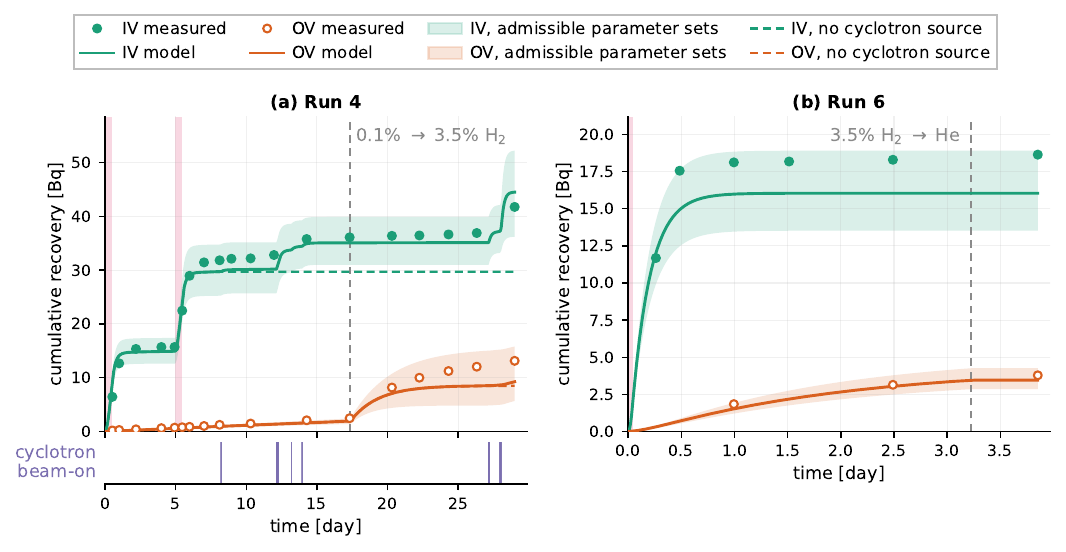}
    \caption{
    Prediction of the two runs excluded from parameter calibration: (a) Run~4 and (b) Run~6. Symbols show the measured cumulative IV and OV recoveries, and solid curves show predictions obtained with the calibrated model without recalibration. Shaded regions denote the prediction range obtained from the admissible parameter sets identified in~\ref{app:parameters}. The vertical dashed lines indicate changes in sweep-gas composition. For Run~4, dashed colored curves show the prediction obtained when the documented cyclotron contribution is omitted while all transport parameters are held fixed. Pink shading denotes BABY irradiation periods, and the lower strip in panel~(a) shows the documented cyclotron beam-on windows.
    }
    \label{fig:prediction}
\end{figure*}

The calibrated model is next evaluated against Runs~4 and~6, which were excluded from parameter estimation. No source or transport parameter is recalibrated using the measured IV or OV recovery from either run. The shaded regions in Fig.~\ref{fig:prediction} show the range of predictions obtained from the admissible parameter sets identified in ~\ref{app:parameters}. These ranges reflect parameter uncertainty within the calibrated model and are not interpreted as formal statistical confidence intervals.

For Run~4, the model reproduces the overall IV recovery history, including the major increases associated with the documented irradiation sequence and the later rise in cumulative recovery. The final measured IV recovery of \SI{41.8}{\becquerel} lies within the predicted range of \SIrange{41.7}{49.2}{\becquerel}. The documented cyclotron contribution is important for reproducing the later IV increase: omitting this source while retaining the calibrated transport parameters substantially reduces the predicted recovery, as shown by the dashed curve in Fig.~\ref{fig:prediction}(a).

The OV response in Run~4 is also reproduced following the transition from \SI{0.1}{\percent} to \SI{3.5}{\percent} \ce{H2}, although the best-fit prediction underestimates the subsequent accumulation. The final measured OV recovery of \SI{13.1}{\becquerel} lies near the upper end of the predicted range of \SIrange{9.6}{13.5}{\becquerel}. This discrepancy is associated with uncertainty in the inventory retained from earlier runs, particularly the vessel inventory accumulated during helium operation. The predicted OV recovery is sensitive to the helium-phase interfacial conductance $L_{\mathrm{He}}$, which influences this accumulation. Thus, while the calibrated model captures the hydrogen-induced OV response, the amount of previously retained tritium remains less tightly constrained.

Run~6 provides a shorter predictive test under a different gas history, beginning under \SI{3.5}{\percent} \ce{H2} and later switching to helium. The model reproduces the rapid initial IV recovery and its subsequent approach to a plateau, although the measured IV recovery remains somewhat higher at later times. The OV recovery is reproduced more closely, including its magnitude and gradual increase during the hydrogen-bearing portion of the run. The switch to helium occurs after most of the measurable recovery has already taken place and produces little additional response in either the measurements or the model.

\subsection{Run-to-run inventory evolution}
\label{sec:inventory}

\begin{figure*}[!ht]
    \centering
    \includegraphics[width=\linewidth]{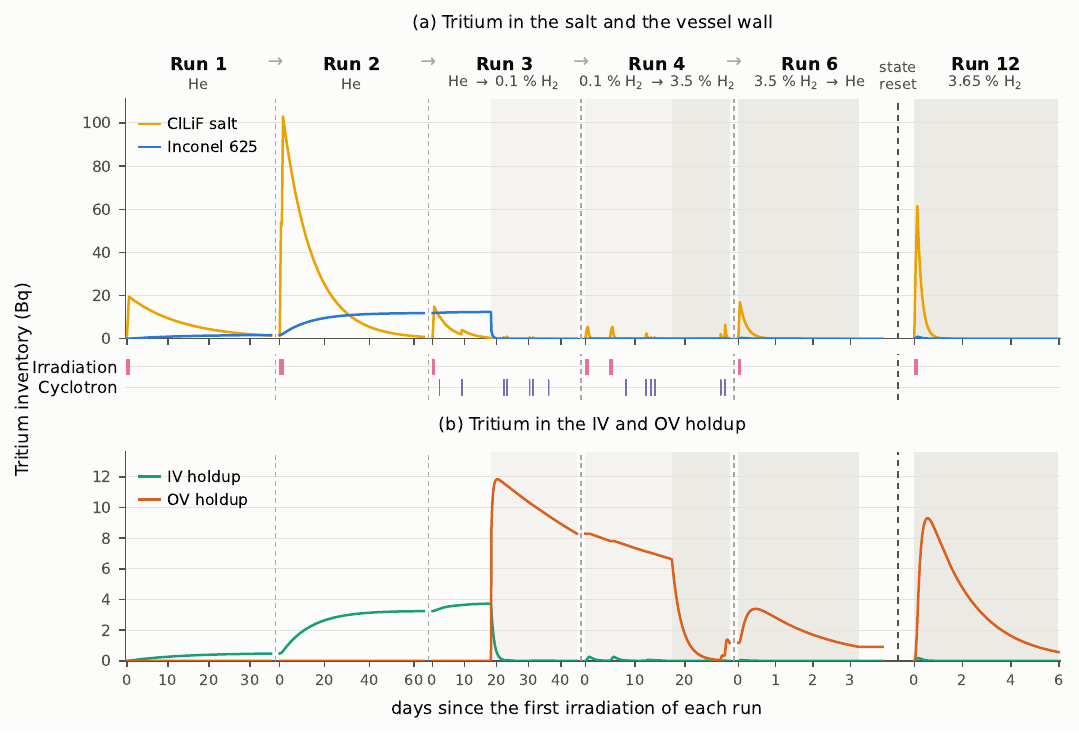}
    \caption{Modeled tritium inventory throughout the BABY-1L run sequence. (a) Tritium inventory in the ClLiF salt and Inconel~625 vessel. (b) Tritium retained in the downstream IV and OV collection hardware. Each column shows elapsed time from the first irradiation of the corresponding run. Runs~1--4 and 6 are simulated continuously, and the state is reset before Run~12. Labels above each column indicate the sweep-gas history, shaded regions denote hydrogen-containing operation, and the intermediate strips show the documented D-T neutron-generator and cyclotron beam-on windows.
    }
    \label{fig:inventory_evolution}
\end{figure*}

Fig.~\ref{fig:inventory_evolution} shows the evolution of tritium inventories in the ClLiF salt, Inconel~625 vessel, and downstream collection systems throughout the BABY-1L run sequence.

During the helium-only Runs~1 and~2, the ClLiF inventory rises during irradiation and gradually decreases afterward as tritium is released through the free surface and transferred into the Inconel vessel. Part of the free-surface release is temporarily retained in the IV collection line, whose inventory increases to approximately \SI{4}{\becquerel} by the end of Run~2. Meanwhile, tritium entering the Inconel vessel accumulates because release from its outer surface is limited by the quadratic recombination term in Eq.~\eqref{eq:outer_release}. The vessel inventory consequently reaches approximately \SI{12}{\becquerel}, while little tritium reaches the OV collection line and its holdup remains negligible. Thus, although the salt inventory is largely depleted by the end of Run~2, appreciable tritium remains stored in the vessel and IV collection line.

During the helium portion of Run~3, the remaining salt inventory continues to decrease, reaching approximately \SI{0.48}{\becquerel} before hydrogen introduction at \SI{18.2}{\day}. The subsequent transition to \SI{0.1}{\percent} \ce{H2} primarily affects the tritium stored in the Inconel vessel. Hydrogen-assisted release rapidly depletes the vessel inventory, while the OV downstream inventory rises sharply to approximately \SI{12}{\becquerel}. At the same time, the IV holdup inventory is rapidly depleted. The OV inventory then decreases more gradually as retained tritium is released to the bubbler. The hydrogen transition therefore shifts the dominant retained inventory from the vessel to the OV collection system.

The OV inventory carried into Run~4 decreases gradually during the initial \SI{0.1}{\percent} \ce{H2} period and more rapidly following the transition to \SI{3.5}{\percent} \ce{H2} at approximately \SI{17.4}{\day}. Meanwhile, the breeder-side inventories remain small apart from transient increases associated with irradiation and cyclotron operation. The continued release of retained OV holdup contributes to recovery during Run~4, demonstrating that the measured recovery is influenced by tritium retained during previous runs.

In Run~6, the OV downstream inventory begins at approximately \SI{1.17}{\becquerel}, carried over from Run~4, and increases to approximately \SI{3.40}{\becquerel} during \SI{3.5}{\percent} \ce{H2} operation as additional tritium enters from the vessel. It subsequently decreases to approximately \SI{0.91}{\becquerel}. Following the switch to helium, the OV inventory remains nearly constant, reflecting the much slower downstream release under helium. Meanwhile, the salt inventory is rapidly depleted after irradiation, and little tritium remains in the breeder by the time the gas composition changes.

Run~12 is treated as a separate sequence because an extended period of hydrogen-containing operation was expected to remove most previously retained tritium. Starting from the reinitialized state, the newly generated salt inventory is rapidly depleted under \SI{3.65}{\percent} \ce{H2}, while tritium passing through the vessel temporarily accumulates in the OV collection line before gradually being recovered. The contrasting inventory histories show that changes in operating conditions affect not only tritium release from the breeder but also where tritium remains stored before collection.

\subsection{Tritium recovery by transport pathway}
\label{sec:recovery_pathways}

\begin{figure*}[!ht]
    \centering
    \includegraphics[width=\linewidth]{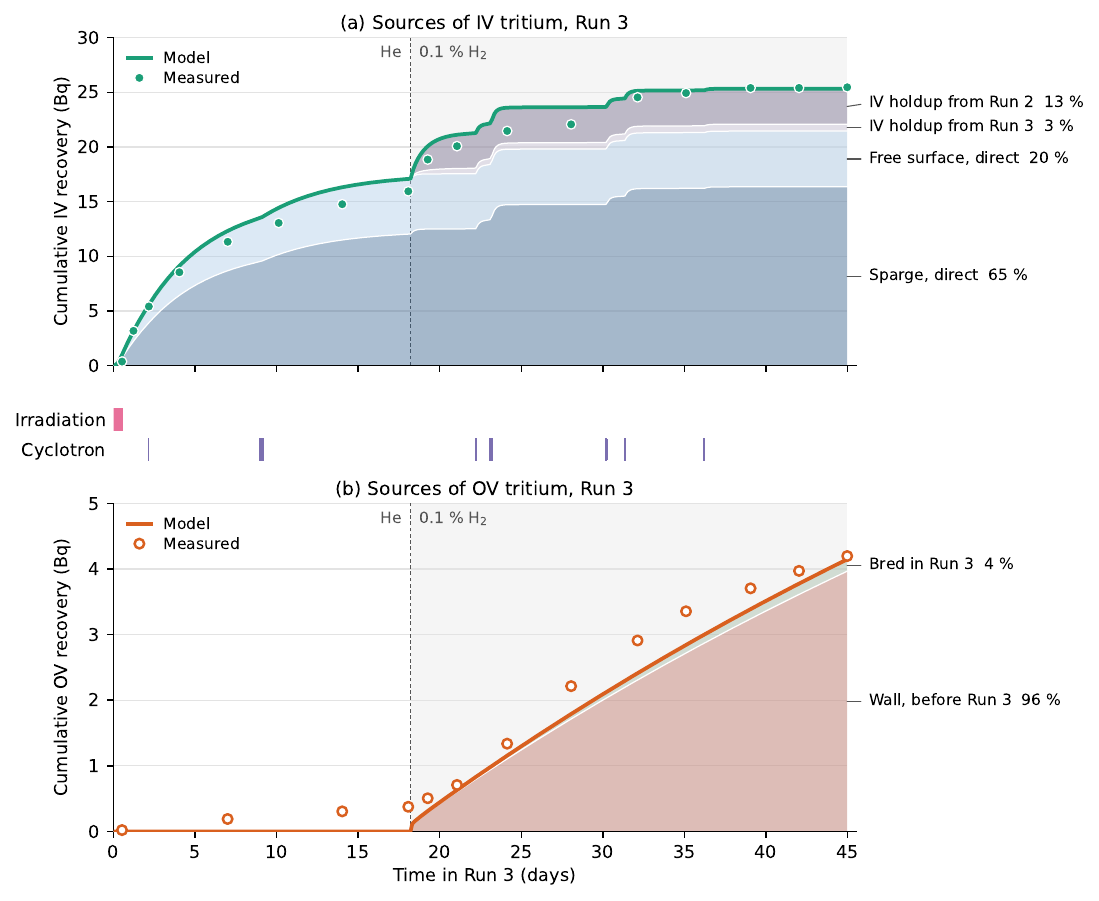}
    \caption{Origin-resolved decomposition of the modeled tritium recovery in Run~3. (a) Cumulative IV recovery separated into direct release through sparging and the free surface, release from IV-line inventory inherited from Run~2, and release from IV-line inventory deposited during Run~3. (b) Cumulative OV recovery separated according to whether the recovered tritium was stored in the Inconel vessel before Run~3 or bred during Run~3. Symbols show the measured cumulative recovery and the solid curves show the total model prediction. The transition from helium to \SI{0.1}{\percent} \ce{H2} occurs at approximately \SI{18.2}{\day}.}
    \label{fig:run3_pathways}
\end{figure*}

The inventory evolution in Fig.~\ref{fig:inventory_evolution} shows that tritium retained during earlier runs can contribute to recovery under subsequent operating conditions. As a representative example, Fig.~\ref{fig:run3_pathways} decomposes the modeled IV and OV recovery in Run~3 by transport pathway and inventory history.

The IV recovery in Run~3 is dominated by tritium removed directly from the salt, primarily through sparging, with smaller contributions from free-surface release and delayed release from IV-line holdup. Approximately \SI{85}{\percent} of the recovered IV tritium is associated with direct salt removal during Run~3, while the remainder includes tritium retained in the IV collection line from earlier operation. The relatively rapid IV response therefore reflects the active salt-removal pathways, although some recovered tritium is inherited from the preceding run.

The OV recovery has a markedly different origin. Approximately \SI{96}{\percent} of the OV tritium recovered during Run~3 was produced during Runs~1 and~2 and retained in the Inconel vessel before Run~3 began. Following hydrogen introduction, this inventory is released from the vessel and temporarily retained in the OV collection line before reaching the bubbler. Consequently, the measured OV recovery during Run~3 is dominated by tritium produced under earlier helium operation rather than by tritium bred during Run~3 itself.

The same history dependence extends to Run~4, for which approximately \SI{87}{\percent} of the modeled OV recovery originates from tritium produced during Runs~1 and~2. These results demonstrate that the IV and OV streams carry different information about the system: IV recovery is more closely associated with current salt removal, whereas OV recovery can be dominated by inventory accumulated during earlier operation. 

\section{Discussion}
\label{sec:discussion}

\subsection{Finite-rate transfer at the ClLiF-Inconel interface}
\label{sec:discussion_interface}

The finite-rate interface condition (Process 4) used in this analysis contains local thermodynamic equilibrium as the limit $L\rightarrow\infty$, where the equivalent tritium partial pressures on the salt and metal sides become equal. A finite $L$ therefore introduces an explicit resistance to salt-metal transfer while retaining the same equilibrium partition relation.

The calibrated BABY-1L conditions are far from this equilibrium limit. The characteristic salt-side Damk\"ohler number remains below approximately $2\times10^{-2}$ over the gas conditions considered and is much smaller under helium. With the present definition, $\mathrm{Da}\ll1$ indicates that interfacial transfer, rather than bulk diffusion, provides the dominant resistance. This interpretation is also consistent with earlier equilibrium versions of the model, which required the assumed salt solubility to increase by approximately $10^{13}$-$10^{14}$ relative to the FLiBe correlation to reproduce the measurements. Although the tritium solubility of ClLiF is not directly known, such a large correction is unlikely to arise from differences in solubility alone, suggesting that the equilibrium formulation was compensating for an unresolved interfacial resistance.

The hydrogen dependence of the recovery measurements provides further information about interfacial transfer. The fitted conductance increases under hydrogen-containing conditions, suggesting that changes in the chemical state of tritium in the salt may influence the fraction available for transfer into the metal. Previous studies of fluoride molten salts have shown that redox conditions can affect tritium speciation and transport~\cite{DelaporteMathurin2026Interface,Fukada2007BeRedox,Kumagai2018}. The present model does not explicitly resolve these chemical processes, and $L(x_{\mathrm{H_2}})$ is therefore interpreted as an effective representation of hydrogen-dependent interfacial transfer rather than an independently measured reaction rate.

Under the dilute conditions considered here, the metal-side term in Eq.~\eqref{eq:salt_metal} is small, so the interfacial flux is approximately $(L/K_H)c_{\mathrm{ClLiF}}$. Consequently, the recovery data primarily constrain $L/K_H$ more directly than $L$ alone. The absolute fitted conductance therefore depends on the assumed ClLiF solubility relation, which is currently approximated using FLiBe data. Nevertheless, the parameter scans constrain the effective conductance from both sides (\ref{app:parameters}), and increasing $L$ toward the equilibrium limit worsens the agreement with the recovery measurements. These results support the use of a finite, hydrogen-dependent interfacial resistance within the present transport framework.

\subsection{Model scope and remaining uncertainties}
\label{sec:discussion_uncertainty}

The present framework captures the dominant IV and OV recovery behavior using a coupled breeder-side transport model and effective downstream retention terms. Its formulation focuses on processes that can be meaningfully constrained by the available measurements, while several additional mechanisms are incorporated through effective parameters. For example, tritium speciation and associated chemical reactions in ClLiF are not explicitly resolved, and salt mixing and bubble-mediated removal are represented through an effective diffusivity and a volumetric sparging term. The recovery data primarily constrain the effective salt diffusivity from below, indicating limited sensitivity to further increases in bulk transport over the admissible range. Because fluid motion is not explicitly resolved, this parameter may also account for enhanced mixing within the molten salt. Similarly, the available experiments do not independently isolate hydrogen-dependent chemistry from bubble-mediated removal, as all hydrogen-containing runs employed submerged sparging. The effective treatment therefore provides a practical description of the observed recovery behavior without introducing additional constitutive parameters that the current measurements cannot independently constrain.

The downstream holdup model reproduces the delayed recovery observed in the IV and OV collection systems, although the physical locations and mechanisms responsible for this delay are not directly identified. Adsorption and isotope exchange on oxidized surfaces in the collection lines are plausible mechanisms~\cite{nishikawa1992}. Retention may also occur within the OV enclosure, where the surrounding furnace and associated structures introduce additional surfaces and potential retention sites. Furthermore, unresolved chemical processes or retention within the molten salt could contribute to the recovery delay through their effects on the breeder-side release history. In the present formulation, some of these effects may be captured by the fitted holdup parameters. The modeled inventories therefore describe an effective distribution of retained tritium consistent with the measured recovery histories, while the specific storage locations would require additional measurements to establish.

Several secondary transport pathways are also simplified or excluded based on their estimated contributions and the available experimental constraints. Exchange through the vessel wall above the melt was found to contribute negligibly at its fitted value and was therefore omitted from the baseline model. Although its admissible variation could influence the predicted OV recovery in Run~4, the current measurements provide limited constraints on this pathway. The model also predicts negligible OV release under helium, while Runs~1 and~2 exhibit small measured contributions of approximately \SI{0.8}{\becquerel} and \SI{1.9}{\becquerel}, respectively. These contributions represent only about \SI{5}{\percent} and \SI{2}{\percent} of the total recovery in the corresponding runs. Their predominantly water-soluble form suggests a possible oxygen- or moisture-mediated release pathway at the outer vessel surface, which is not included in the present formulation. Although its contribution to the measured recovery is relatively small, this pathway could affect the estimated vessel inventory carried into subsequent runs.

Uncertainty in the predicted recovery also reflects the available constraints on earlier inventory accumulation. In particular, the late-time OV recovery in Run~4 is sensitive to the helium-phase interfacial conductance $L_{\mathrm{He}}$, which influences tritium storage in the vessel during Runs~1 and~2. The measured Run~4 OV recovery lies within the range predicted by parameter sets satisfying the calibration criterion, although the reported parameter set underestimates its late-time recovery. This sensitivity highlights the importance of constraining inventory accumulation across operating conditions. Additional sources of uncertainty include the use of FLiBe-based correlations for ClLiF solubility and diffusivity, literature transport properties for Inconel~625, and assumptions about initial inventories, particularly the reinitialized state assigned to Run~12. These uncertainties affect the interpretation of individual transport coefficients, while the principal recovery trends and cross-run inventory effects remain consistent with the available observations.

\subsection{Implications for future experiments}
\label{sec:discussion_experiments}

The present analysis provides guidance for designing experiments that more directly constrain the transport processes governing tritium recovery. In particular, hydrogen introduction without submerged sparging would help isolate hydrogen-dependent transport and release from bubble-mediated removal. Additional hydrogen concentrations under otherwise comparable conditions would further constrain the gas-composition dependence of effective transport rates. Such measurements would help distinguish mechanisms that produce similar recovery responses under the operating conditions of BABY-1L.

Independent characterization of the collection systems would provide complementary information on the observed recovery delay. Tracer or washout measurements of the IV collection line and OV enclosure, including furnace-associated structures and downstream tubing, could help identify the locations and timescales of temporary retention. Measurements closer to the vessel outlets, upstream of the collection hardware, would provide a more direct estimate of breeder-side release and help separate it from subsequent holdup. Improved neutron-source characterization, controlled initial inventories, and sufficiently long post-irradiation monitoring would also strengthen the interpretation of cumulative recovery measurements.

For application to other molten salts, a single experiment incorporating multiple controlled operating stages could provide a practical basis for recalibrating the effective transport model. Such a sequence could begin with irradiation under helium without sparging to characterize tritium accumulation and release under unsparged conditions, followed by a source-off period to observe the natural recovery response. Hydrogen could then be introduced without sparging to examine the mobilization of retained tritium, followed by sparging at fixed hydrogen concentration to quantify the additional contribution of bubble-mediated removal. The duration and irradiation history of each stage would need to preserve sufficient tritium inventory for the subsequent comparisons. With independently characterized downstream retention, time-resolved IV and OV measurements throughout this sequence could provide complementary constraints on salt removal, vessel transport, and inventory carryover. Although such an experiment would not uniquely determine every material and interfacial parameter, it could improve the transferability of the framework and reduce uncertainty associated with the operating history.

\section{Conclusions}
\label{sec:conclusions}

A coupled tritium-transport framework was developed for the BABY-1L experiments by combining a two-dimensional FESTIM model of the ClLiF breeder and Inconel~625 vessel with reduced-order descriptions of downstream IV and OV retention and release. A single parameter set was calibrated using Runs~1, 2, 3, and~12 and then applied without recalibration to Runs~4 and~6. The model reproduces the principal temporal features of the IV and OV recovery histories across substantially different irradiation, sparging, temperature, and sweep-gas conditions, while the remaining prediction uncertainty is concentrated in a limited number of weakly constrained transport and source parameters.

The analysis shows that the measured IV and OV signals represent different parts of the tritium transport history. IV recovery is dominated by direct removal from the salt, especially through sparging, whereas OV recovery can be dominated by tritium stored previously in the Inconel vessel and downstream collection system. Hydrogen-containing operation redistributes this inventory by accelerating salt removal, enhancing effective transfer through the salt-metal pathway, enabling isotope exchange at the outer vessel surface, and promoting downstream remobilization. As a result, tritium produced in one operating period can remain within the system and be recovered during a later run under different conditions.

This run-to-run memory has a direct consequence for tritium accountancy. Cumulative recovery from an individual campaign cannot in general be interpreted as the tritium produced during that campaign alone. The relevant balance must include inventory retained in the breeder, vessel, and downstream collection hardware and must remain closed across successive operating periods. The present framework therefore provides a physically consistent basis for separating tritium production, transport, storage, and delayed recovery in breeding experiments, while also identifying the measurements needed to better resolve salt-metal transfer, downstream retention, hydrogen-dependent transport, and absolute source normalization. Beyond interpreting the existing BABY-1L measurements, the framework identifies targeted experiments needed to distinguish hydrogen-dependent transport, breeder-side retention, and downstream holdup, providing a basis for improving both tritium recovery modeling and experimental accountancy.

\section*{Data Availability}

The experimental data used in this study are publicly available through the LIBRA Project GitHub repositories
(\url{https://github.com/LIBRA-project}). 

\section*{Code Availability}

The analysis, data-processing, and modeling code used in this work is publicly available at \url{https://github.com/LIBRA-project/BABY-ClLiF-FESTIM}. The version used to produce the results in this paper is archived on Zenodo~\cite{yang2026babycode}.

\section*{Acknowledgements}
This material is based upon work supported by the National Science Foundation under Grant No. 2449339. Any opinions, findings, and 
conclusions or recommendations expressed in this material are those of the authors and do not necessarily reflect the views of the National 
Science Foundation.

\appendix

\section{Calibrated parameters and constraint scans}
\label{app:parameters}

The negative log-posterior includes log-normal priors on the TBR and neutron-rate correction factors. The TBR prior is centered on the OpenMC prediction ($2.08\times10^{-3}$, with a 15\,\% width), while the neutron-rate factors are centered on unity with widths determined by the activation-foil measurement uncertainties. An additional penalty constrains the OV holdup release under helium based on the \SI{10}{ppm} \ce{H2} impurity in the sweep gas.

The surrogate-based parameter search uses an initial Nelder-Mead optimization, followed by differential evolution and a final Nelder-Mead refinement, implemented using SciPy. Positive parameters are optimized on a logarithmic scale. Following calibration, the downstream parameters are refined using the FESTIM-calculated release histories.

Table~\ref{tab:params} reports the calibrated parameters and their admissible ranges. Each range is obtained by varying one parameter while re-optimizing the others using the surrogate. The admissibility criterion is
$\Delta\mathcal{J} \leq 5.33$, corresponding to $1.92\,\chi^2_{\mathrm{red}}$ with $\chi^2_{\mathrm{red}}=2.78$.
The resulting ranges reflect this calibration criterion rather than formal statistical confidence intervals.

\begin{table*}[!ht]
\centering
\small
\caption{Calibrated model parameters and their admissible ranges based on Runs~1, 2, 3, and~12. The ranges are obtained by profiling the calibration objective using the surrogate model, with bounds interpolated between the evaluated profile points.}
\label{tab:params}
\begin{tabularx}{\textwidth}{@{}l X l X@{}}
\toprule
\textbf{Parameter} & \textbf{Meaning} & \textbf{Estimate} & \textbf{Admissible range} \\
\midrule

\multicolumn{4}{@{}l}{\textit{Source}} \\

TBR
& Tritium bred per source neutron
& \num{2.32e-3}
& \numrange{1.99e-3}{2.71e-3} \\

$\eta$
& Tritium atoms per unit recorded cyclotron charge
& \num{1.27e14}
& \numrange{0.76e14}{1.86e14} \\

$\rho_1$
& Run~1 neutron-rate factor
& \num{1.286}
& \numrange{1.05}{1.57} \\

$\rho_2$
& Run~2 neutron-rate factor
& \num{1.038}
& \numrange{0.89}{1.22} \\

$\rho_3$
& Run~3 neutron-rate factor
& \num{0.882}
& \numrange{0.71}{1.09} \\

$\rho_{12}$
& Run~12 neutron-rate factor
& \num{1.046}
& \numrange{0.88}{1.23} \\

\addlinespace[2pt]
\multicolumn{4}{@{}l}{\textit{Breeder-side transport}} \\

$k_d$
& Free-surface mass-transfer coefficient
& \SI{5.24e-8}{\meter\per\second}
& \SIrange{4.7e-8}{8.2e-8}{\meter\per\second} \\

$D_{\mathrm{ClLiF}}$
& Effective diffusivity of the melt at \SI{650}{\degreeCelsius}
& \SI{2.2e-7}{\meter\squared\per\second}
& $\geq$\,\SI{3.6e-9}{\meter\squared\per\second}\textsuperscript{\ensuremath{\dagger}} \\

$\lambda_{\ce{H2}}$
& Sparging removal rate with hydrogen present
& \SI{5.54e-5}{\per\second}
& \SIrange{4.4e-5}{6.5e-5}{\per\second} \\

$\lambda_{\mathrm{He}}$
& Sparging removal rate under helium
& \SI{1.91e-6}{\per\second}
& \SIrange{9.7e-7}{3.2e-6}{\per\second} \\

$L_{\mathrm{He}}$
& ClLiF-Inconel interfacial conductance under helium
& \SI{8.33e11}{\per\meter\squared\per\second\per\pascal}
& \SIrange{5.5e11}{12.6e11}{\per\meter\squared\per\second\per\pascal} \\

$L_{1000}$
& ClLiF-Inconel interfacial conductance at \SI{1000}{ppm} \ce{H2}
& \SI{4.21e12}{\per\meter\squared\per\second\per\pascal}
& \SIrange{3.3e12}{6.6e12}{\per\meter\squared\per\second\per\pascal} \\

\addlinespace[2pt]
\multicolumn{4}{@{}l}{\textit{Downstream transport}} \\

$\alpha_{\mathrm{IV}}$
& IV-line deposition fraction
& \num{0.0287}
& \numrange{0.014}{0.044} \\

$\alpha_{\mathrm{OV}}$
& OV-line deposition fraction
& \num{0.987}
& \numrange{0.92}{1.00} \\

$k_{\mathrm{IV,H_2}}$
& Increase in IV holdup release rate per \SI{1000}{ppm} \ce{H2}
& \SI{1.23e-5}{\per\second}
& \SIrange{0.12e-5}{3.0e-5}{\per\second} \\

$k_{\mathrm{OV,H_2}}$
& Increase in OV holdup release rate per \SI{1000}{ppm} \ce{H2}
& \SI{1.69e-7}{\per\second}
& \SIrange{1.06e-7}{2.53e-7}{\per\second} \\

$k_{\mathrm{IV,He}}$
& IV holdup release rate under helium
& \SI{2.9e-9}{\per\second}
& $\lesssim$\,\SI{1e-7}{\per\second}\textsuperscript{\ensuremath{\dagger}} \\

$k_{\mathrm{OV,He}}$
& OV holdup release rate under helium
& \SI{1.7e-9}{\per\second}
& $\lesssim$\,\SI{1e-7}{\per\second}\textsuperscript{\ensuremath{\dagger}} \\

\bottomrule
\end{tabularx}

\vspace{0.4em}
\raggedright
\footnotesize
\textsuperscript{\ensuremath{\dagger}} The reported value represents a one-sided constraint.
\end{table*}

\bibliographystyle{elsarticle-num}
\bibliography{refs}

@article{Abdou2021FuelCycle,
  author  = {Abdou, Mohamed and Riva, Marco and Ying, Alice and Day, Christian
             and Loarte, Alberto and Baylor, Larry R. and Humrickhouse, Paul
             and Fuerst, Thomas F. and Cho, Seungyon},
  title   = {Physics and technology considerations for the deuterium--tritium
             fuel cycle and conditions for tritium fuel self sufficiency},
  journal = {Nuclear Fusion},
  volume  = {61},
  number  = {1},
  pages   = {013001},
  year    = {2021},
  doi     = {10.1088/1741-4326/abbf35},
  url ={https://iopscience.iop.org/article/10.1088/1741-4326/abbf35}
}

@article{Meschini2023Tritium,
  author  = {Meschini, Samuele and Ferry, Sara E. and Delaporte-Mathurin, R{\'e}mi and Whyte, Dennis G.},
  title   = {Modeling and analysis of the tritium fuel cycle for {ARC}- and {STEP}-class {D-T} fusion power plants},
  journal = {Nuclear Fusion},
  volume  = {63},
  number  = {12},
  pages   = {126005},
  year    = {2023},
  doi     = {10.1088/1741-4326/acf3fc},
  url = {https://iopscience.iop.org/article/10.1088/1741-4326/acf3fc/meta}
}

@article{DelaporteMathurin2024FESTIM,
  author  = {Delaporte-Mathurin, R{\'e}mi and Dark, James and Ferrero, Gabriele and Hodille, Etienne A. and Kulagin, Vladimir and Meschini, Samuele},
  title   = {{FESTIM}: An open-source code for hydrogen transport simulations},
  journal = {International Journal of Hydrogen Energy},
  volume  = {63},
  pages   = {786--802},
  year    = {2024},
  doi     = {10.1016/j.ijhydene.2024.03.184},
  url     = {https://doi.org/10.1016/j.ijhydene.2024.03.184}
}

@article{Dark2025FESTIMv2,
  author  = {Dark, James and Delaporte-Mathurin, R{\'e}mi and Dokken, J{\o}rgen S. and Yang, Huihua and Khurana, Chirag and Dunnell, Kaelyn and Ferrero, Gabriele and Kulagin, Vladimir and Meschini, Samuele and Dufour, Jonathan and Hodille, Etienne A.},
  title   = {{FESTIM} v2.0: Upgraded framework for multi-species hydrogen transport and enhanced performance},
  journal = {International Journal of Hydrogen Energy},
  volume  = {220},
  pages   = {153987},
  year    = {2026},
  doi     = {10.1016/j.ijhydene.2026.153987},
  url     = {https://doi.org/10.1016/j.ijhydene.2026.153987}
}

@article{DelaporteMathurin2025BABY,
  author  = {Delaporte-Mathurin, R{\'e}mi and Goles, Nikola and Ball, John and
             Dunn, Collin and Edwards, Emily and Ferry, Sara and Lamere, Edward
             and Lanzrath, Andrew and Leccacorvi, Rick and Meschini, Samuele
             and Peterson, Ethan and Segantin, Stefano and Vieira, Rui and
             Whyte, Dennis and Zhou, Weiyue and Woller, Kevin B.},
  title   = {Advancing tritium self-sufficiency in fusion power plants:
             insights from the {BABY} experiment},
  journal = {Nuclear Fusion},
  volume  = {65},
  number  = {2},
  pages   = {026037},
  year    = {2025},
  doi     = {10.1088/1741-4326/ada2ab},
  url = {https://iopscience.iop.org/article/10.1088/1741-4326/ada2ab}
}

@article{Ferry2022LIBRA,
  author  = {Ferry, Sara E. and Woller, Kevin B. and Peterson, Ethan E. and Sorensen, Caroline and Whyte, Dennis G.},
  title   = {The {LIBRA} Experiment: Investigating Robust Tritium Accountancy in Molten {FLiBe} Exposed to a {D-T} Fusion Neutron Spectrum},
  journal = {Fusion Science and Technology},
  volume  = {79},
  number  = {1},
  pages   = {13--35},
  year    = {2023},
  doi     = {10.1080/15361055.2022.2078136},
  url     = {https://doi.org/10.1080/15361055.2022.2078136}
}

@article{DelaporteMathurin2026BABY1L,
  author  = {Delaporte-Mathurin, R{\'e}mi and Goles, Nikola and Dunn, Collin and Edwards, Emily and Ferry, Sara and MacDonald, Ross and Peterson, Ethan and Pettinari, Davide and Segantin, Stefano and Zhou, Weiyue and Woller, Kevin B.},
  title   = {{BABY} {1L}: First Tritium Breeding Campaign Results},
  journal = {Nuclear Fusion},
  volume  = {66},
  number  = {7},
  pages   = {076046},
  year    = {2026},
  doi     = {10.1088/1741-4326/ae6f31},
  url     = {https://doi.org/10.1088/1741-4326/ae6f31}
}

@misc{baby1l_run1,
  author       = {{LIBRA-project}},
  title        = {{BABY-1L run 1: experimental data}},
  howpublished = {GitHub repository},
  version      = {v0.6},
  year         = {2024},
  url          = {https://github.com/LIBRA-project/BABY-1L-run-1/tree/v0.6},
  urldate      = {2026-08-14}
}

@misc{baby1l_run2,
  author       = {{LIBRA-project}},
  title        = {{BABY-1L run 2: experimental data}},
  howpublished = {GitHub repository},
  version      = {v0.5},
  year         = {2024},
  url          = {https://github.com/LIBRA-project/BABY-1L-run-2/tree/v0.5},
  urldate      = {2026-08-14}
}

@misc{baby1l_run3,
  author       = {{LIBRA-project}},
  title        = {{BABY-1L run 3: experimental data}},
  howpublished = {GitHub repository},
  version      = {v0.2},
  year         = {2025},
  url          = {https://github.com/LIBRA-project/BABY-1L-run-3/tree/v0.2},
  urldate      = {2026-08-14}
}

@misc{baby1l_run4,
  author       = {{LIBRA-project}},
  title        = {{BABY-1L run 4: experimental data}},
  howpublished = {GitHub repository},
  version      = {v0.1},
  year         = {2025},
  url          = {https://github.com/LIBRA-project/BABY-1L-run-4/tree/v0.1},
  urldate      = {2026-08-14}
}

@misc{baby1l_run6,
  author       = {{LIBRA-project}},
  title        = {{BABY-1L run 6: experimental data}},
  howpublished = {GitHub repository},
  year         = {2025},                
  url          = {https://github.com/LIBRA-project/BABY-1L-run-6/tree/v0.1},
  urldate      = {2026-08-14}
}

@misc{baby1l_run12,
  author       = {{LIBRA-project}},
  title        = {{BABY-1L run 12: experimental data}},
  howpublished = {GitHub repository},
  year         = {2025},                 
  url          = {https://github.com/LIBRA-project/BABY-1L-run-12/tree/v0.1},
  urldate      = {2026-08-14}
}

@article{Perujo1996LowPressureTritium,
  author  = {Perujo, A. and Douglas, K. and Serra, E.},
  title   = {Low pressure tritium interaction with {Inconel 625} and {AISI 316L} stainless steel surfaces: an evaluation of the recombination and adsorption constants},
  journal = {Fusion Engineering and Design},
  volume  = {31},
  number  = {2},
  pages   = {101--108},
  year    = {1996},
  month   = {jun},
  doi     = {10.1016/0920-3796(94)00434-X},
  url ={https://www.sciencedirect.com/science/article/abs/pii/092037969400434X?via%3Dihub}
}

@article{Ricapito2012Tritium,
  author  = {Ricapito, Italo and Calderoni, P. and Poitevin, Yves and Sedano, Luis},
  title   = {Tritium transport modeling for breeding blanket: State of the art and strategy for future development in the {EU} fusion program},
  journal = {Fusion Engineering and Design},
  volume  = {87},
  number  = {5--6},
  pages   = {793--797},
  year    = {2012},
  month   = {aug},
  doi     = {10.1016/j.fusengdes.2012.02.024},
  url     = {https://doi.org/10.1016/j.fusengdes.2012.02.024}
}

@techreport{FESAC2020,
  author      = {{Fusion Energy Sciences Advisory Committee}},
  title       = {Powering the Future: Fusion \& Plasmas},
  subtitle    = {A Long-Range Plan to Deliver Fusion Energy and to Advance Plasma Science},
  institution = {U.S. Department of Energy, Office of Science},
  year        = {2020},
  type        = {Long-Range Plan},
  url         = {https://science.osti.gov/-/media/fes/fesac/pdf/2020/202012/FESAC_Report_2020_Powering_the_Future.pdf}
}

@techreport{DOE2026FusionRoadmap,
  author      = {{U.S. Department of Energy}},
  title       = {Fusion Science and Technology Roadmap},
  institution = {U.S. Department of Energy, Office of Science},
  year        = {2026},
  month       = {Jun},
  url         = {https://www.energy.gov/documents/fusion-science-and-technology-roadmap}
}

@article{Saraswat2026FLiBePermeation,
  author  = {Saraswat, Abhishek and Zhou, Weiyue and Kim, Nayoung and Cota, Jaron F. and Zheng, Guiqiu and Khechfe, Alexander A. and Barthel, Caroline S. and Short, Michael P. and Delaporte-Mathurin, R{\'e}mi and Woller, Kevin B.},
  title   = {Permeation behaviour of hydrogen isotopes in molten {FLiBe} {(2LiF-BeF$_2$}): Identifying sources of uncertainty and associated measurement challenges},
  journal = {International Journal of Hydrogen Energy},
  volume  = {253},
  pages   = {156016},
  year    = {2026},
  doi     = {10.1016/j.ijhydene.2026.156016},
  url     = {https://doi.org/10.1016/j.ijhydene.2026.156016}
}

@article{Calderoni2008FLIBE,
  author  = {Calderoni, P. and Sharpe, P. and Hara, M. and Oya, Y.},
  title   = {Measurement of tritium permeation in {FLiBe} {(2LiF-BeF$_2$)}},
  journal = {Fusion Engineering and Design},
  volume  = {83},
  number  = {7--9},
  pages   = {1331--1334},
  year    = {2008},
  doi     = {10.1016/j.fusengdes.2008.05.016},
  url     = {https://doi.org/10.1016/j.fusengdes.2008.05.016}
}

@misc{Yang2026Multidimensional,
  author        = {Yang, Huihua and Saraswat, Abhishek and Zhou, Weiyue and Woller, Kevin and Dark, James and Khurana, Chirag and Dunnell, Kaelyn and Peterson, Ethan and Delaporte-Mathurin, R{\'e}mi},
  title         = {Quantifying Multidimensional Transport Effects on Permeability Inference in {FLiBe} Systems Using a Validation-Informed Modeling Framework},
  year          = {2026},
  eprint        = {2605.12750},
  archivePrefix = {arXiv},
  primaryClass  = {physics.comp-ph},
  doi           = {10.48550/arXiv.2605.12750},
  url           = {https://arxiv.org/abs/2605.12750}
}

@misc{DelaporteMathurin2026Interface,
  author        = {Delaporte-Mathurin, R{\'e}mi and Dark, James},
  title         = {When chemical potential continuity fails: kinetic interface models for hydrogen isotope transport},
  year          = {2026},
  eprint        = {2608.26231},
  archivePrefix = {arXiv},
  primaryClass  = {cond-mat.mtrl-sci},
  doi           = {10.48550/arXiv.2608.26231},
  url           = {https://arxiv.org/abs/2608.26231}
}

@article{Gervasini1984Inconel625,
  author  = {Gervasini, G. and Camposilvan, J. and Reiter, F.},
  title   = {Solubility and Diffusivity Measurements of Protium and Deuterium in {Inconel 625}},
  journal = {Fusion Technology},
  volume  = {6},
  number  = {2P2},
  pages   = {428--433},
  year    = {1984},
  doi     = {10.13182/FST84-A23218},
  url     = {https://doi.org/10.13182/FST84-A23218}
}

@article{Pearson2018TritiumSupply,
  author  = {Pearson, Richard J. and Antoniazzi, Armando B. and Nuttall, William J.},
  title   = {Tritium supply and use: a key issue for the development of nuclear fusion energy},
  journal = {Fusion Engineering and Design},
  volume  = {136},
  pages   = {1140--1148},
  year    = {2018},
  month   = {nov},
  doi     = {10.1016/j.fusengdes.2018.04.090},
  url     = {https://doi.org/10.1016/j.fusengdes.2018.04.090}
}

@article{Anderl2004Flibe,
  author  = {Anderl, R. A. and Fukada, S. and Smolik, G. R. and Pawelko, R. J. and Schuetz, S. T. and Sharpe, J. P. and Merrill, B. J. and Petti, D. A. and Nishimura, H. and Terai, T. and Tanaka, S.},
  title   = {Deuterium/tritium behavior in {Flibe} and {Flibe}-facing materials},
  journal = {Journal of Nuclear Materials},
  volume  = {329--333},
  number  = {1--3, Part B},
  pages   = {1327--1331},
  year    = {2004},
  doi     = {10.1016/j.jnucmat.2004.04.220},
  url     = {https://doi.org/10.1016/j.jnucmat.2004.04.220}
}

@article{Suzuki1998TritiumSpecies,
  author  = {Suzuki, Atsushi and Terai, Takayuki and Tanaka, S.},
  title   = {Change of tritium species in {Li$_2$BeF$_4$} molten salt breeder under neutron irradiation at elevated temperature},
  journal = {Journal of Nuclear Materials},
  volume  = {258--263},
  pages   = {519--524},
  year    = {1998},
  month   = {oct},
  doi     = {10.1016/S0022-3115(98)00423-1},
  url     = {https://doi.org/10.1016/S0022-3115(98)00423-1}
}

@article{Terai1996Intrexflibe,
  author  = {Terai, Takayuki and Suzuki, Akihiro and Tanaka, Satoru},
  title   = {In-Situ Tritium Release Experiment from Molten {Li$_2$BeF$_4$} Salt Under Neutron Irradiation at Elevated Temperatures ({INTREXFLIBE})},
  journal = {Fusion Technology},
  volume  = {30},
  number  = {3P2A},
  pages   = {911--915},
  year    = {1996},
  doi     = {10.13182/FST96-A11963054},
  url     = {https://doi.org/10.13182/FST96-A11963054}
}

@article{Li2019TokamakDevelopment,
  author  = {Li, Jiangang and Ni, Mingjiu and Lu, Yu},
  title   = {The frontier and perspective for tokamak development},
  journal = {National Science Review},
  volume  = {6},
  number  = {3},
  pages   = {382--383},
  year    = {2019},
  month   = {mar},
  doi     = {10.1093/nsr/nwz029},
  url     = {https://doi.org/10.1093/nsr/nwz029}
}

@article{Kantarci2005BubbleColumn,
  author  = {Kantarci, Nigar and Borak, Fahir and Ulgen, Kutlu O.},
  title   = {Bubble column reactors},
  journal = {Process Biochemistry},
  volume  = {40},
  number  = {7},
  pages   = {2263--2283},
  year    = {2005},
  month   = {jun},
  doi     = {10.1016/j.procbio.2004.10.004},
  url     = {https://doi.org/10.1016/j.procbio.2004.10.004}
}

@article{Evans2026GasSparging,
  author  = {Evans, Anthony and Rakib, G. S. and Vergari, Lorenzo},
  title   = {Physics and engineering review of gas sparging in molten salt reactors},
  journal = {Nuclear Engineering and Design},
  volume  = {446},
  pages   = {114624},
  year    = {2026},
  month   = {jan},
  doi     = {10.1016/j.nucengdes.2025.114624},
  url     = {https://doi.org/10.1016/j.nucengdes.2025.114624}
}

@article{Kumagai2018,
  author  = {Kumagai, Kohki and Tanaka, Teruya and Yagi, Juro and Watanabe, Takashi and Sato, Fuminobu and Tamaki, Shingo and Murata, Isao and Sagara, Akio},
  title   = {Control of Chemical Forms of Tritium in {FLiNaK} under Low Flux Neutron Irradiation},
  journal = {Plasma and Fusion Research},
  volume  = {13},
  pages   = {3404071},
  year    = {2018},
  doi     = {10.1585/pfr.13.3404071},
  url     = {https://doi.org/10.1585/pfr.13.3404071}
}

@article{Fukada2007BeRedox,
  author  = {Fukada, S. and Simpson, M. F. and Anderl, R. A. and Sharpe, J. P. and Katayama, K. and Smolik, G. R. and Oya, Y. and Terai, T. and Okuno, K. and Hara, M. and Petti, D. A. and Tanaka, S. and Sze, D. K. and Sagara, A.},
  title   = {Reaction rate of beryllium with fluorine ion for {FLiBe} redox control},
  journal = {Journal of Nuclear Materials},
  volume  = {367--370},
  pages   = {1190--1196},
  year    = {2007},
  month   = {aug},
  doi     = {10.1016/j.jnucmat.2007.03.218},
  url     = {https://doi.org/10.1016/j.jnucmat.2007.03.218}
}

@article{Perevezentsev2007JET,
  author  = {Perevezentsev, A. N. and Bell, A. C. and Rivkis, L. A. and Filin, V. M. and Gushin, V. V. and Belyakov, M. I. and Bulkin, V. I. and Prykina, I. G. and Kravchenko, I. M. and Semenov, A. A. and Davidov, A. I. and Eliseev, S. P. and Titov, D. V.},
  title   = {Experimental Trials of Methods for Metal Detritiation for {JET}},
  journal = {Fusion Science and Technology},
  volume  = {52},
  number  = {1},
  pages   = {84--99},
  year    = {2007},
  doi     = {10.13182/FST07-16},
  url     = {https://doi.org/10.13182/FST07-16}
}

@software{yang2026babycode,
  author    = {Yang, Huihua and Delaporte-Mathurin, R{\'e}mi and Pettinari, D. and Dark, James},
  title     = {{LIBRA-project/BABY-ClLiF-FESTIM: release v1.0}},
  year      = {2026},
  month     = nov,
  publisher = {Zenodo},
  version   = {v1.0},
  doi       = {10.5281/zenodo.23987645},
  url       = {https://doi.org/10.5281/zenodo.23987645}
}

@article{nishikawa1992,
  author  = {Nishikawa, Masabumi and Takeishi, Toshiharu and Kawamura, Yoshinori and Takagi, Yuji and Matsumoto, Yuzuru},
  title   = {Tritium Mass Balance in the Piping System of a Fusion Reactor},
  journal = {Fusion Technology},
  volume  = {21},
  number  = {2P2},
  pages   = {878--882},
  year    = {1992},
  doi     = {10.13182/FST92-A29860},
  url = {https://www.tandfonline.com/doi/abs/10.13182/FST92-A29860}
}

\end{document}